\documentclass[11pt,a4paper]{article}
\usepackage{jheppub}
\usepackage{amsmath}
\usepackage{amssymb}
\usepackage{fontspec}
\usepackage[dvipsnames]{xcolor}
\definecolor{analysiscolor}{rgb}{0.511719, 0.136719, 0.488281}
\definecolor{datacolor}{rgb}{0.078125, 0.3125, 0.609375}
\definecolor{orange}{rgb}{0.707031, 0.332031, 0}
\definecolor{purple}{rgb}{0.441406, 0.191406, 0.628906}
\definecolor{reviewgreen}{rgb}{0, 0.503906, 0}
\definecolor{theorycolor}{rgb}{0.609375, 0.253906, 0.0390625}
\usepackage{colortbl}
\usepackage{booktabs}
\usepackage{url}
\usepackage{cancel}
\usepackage{graphicx}
\usepackage{microtype}
\ifx\hypersetup\undefined
  \AtBeginDocument{%
    \hypersetup{pdfusetitle,
 bookmarks=true,bookmarksnumbered=true,bookmarksopen=false,
 breaklinks=true,pdfborder={0 0 1},backref=false,colorlinks=true,
 linkcolor=blue,citecolor=blue,urlcolor=blue}
  }
\else
  \hypersetup{
 bookmarksnumbered=true,bookmarksopen=false,
 breaklinks=true,pdfborder={0 0 1},colorlinks=true,
 linkcolor=blue,citecolor=blue,urlcolor=blue}
\fi

\makeatletter

\title{Forward Scattering from Screening Masses \\
in the 3D Ising Model}

\author{José Matos}

\affiliation{Laboratory of Physics for Materials and Emerging Technologies (LaPMET),
Centro de Física das Universidades do Minho e Porto (CF-UM-UP), Departamento
de Física e Astronomia, Faculdade de Ciências, Universidade do Porto,
Rua do Campo Alegre s/n, 4169-007 Porto, Portugal.\\
 Fakultät für Physik, Universität Bielefeld, Bielefeld, D-33615, Germany}

\emailAdd{jose.bouradematos@gmail.com}

\abstract{We determine the lowest spin-coupled screening masses of the three-dimensional
Ising theory on $\mathbb{R}^{2}\times S^{1}$, with periodic and $\mathbb{Z}_{2}$-twisted
boundary conditions. Monte Carlo measurements give the universal critical
screening gaps and follow their crossover into
the massive disordered phase. At large circumference, Lüscher's relation
connects the finite-circle corrections to the decompactified forward
scattering amplitude and its derivatives at the subthreshold point
$(s,t,u)=(2m^{2},0,2m^{2})$. Combining the two sectors, we obtain
$\Lambda_{0,0}=-20.11(22)_{\mathrm{fit}}(18)_{\mathrm{sys}}$ and
$\Lambda_{2,0}=0.60(21)_{\mathrm{fit}}(17)_{\mathrm{sys}}$. These
results are compatible with numerical S-matrix bootstrap bounds and
their central values lie close to the lower boundary of the estimated
allowed region.}

\pdfpageheight\paperheight
\pdfpagewidth\paperwidth

\providecommand{\tabularnewline}{\\}

\usepackage[font=small,labelfont=bf,labelsep=period]{caption}
\usepackage{placeins}

\makeatother

\begin{document}
\maketitle

\section{Introduction }\label{sec:introduction}

Finite temperature can fundamentally change the infrared physics of
a quantum field theory. It can drive phase transitions, modify the
spectrum of excitations, and generate screening scales that govern
the long-distance behaviour of spatial correlations. Determining these
scales remains challenging in systems such as quantum critical matter
\cite{Chubukov:1993aau,Sachdev:2009fs} and strongly interacting
QCD \cite{Laine:2003bd,DallaBrida:2021ddx,Giusti:2024ohu},
even when the zero-temperature theory is well understood.

We use Monte Carlo to study the lowest spin-coupled screening masses
of the three-dimensional Ising theory on $\mathbb{R}^{2}\times S^{1}$,
at zero magnetic field, with periodic (P) and anti-periodic (AP) boundary
conditions around the compact direction. The periodic compactification
describes finite temperature, $T=L^{-1}_{z}$, while the anti-periodic
compactification inserts the $\mathbb{Z}_{2}$ symmetry operator in
the thermal trace. These sectors have previously been studied through
symmetry-twisted partition-function ratios \cite{Matos:2026kgi}. Critical
correlation lengths with periodic and anti-periodic boundary conditions
have also been studied in other finite geometries \cite{Henkel:1985gk,Weston:1990gt,Weigel:1999ns,Weigel:2000ey}.{}
Here, we follow the screening spectra from criticality into the massive
disordered phase.

In a conformal field theory (CFT), temperature sets the only scale,
such that any nonzero screening mass takes the form $m_{\mathrm{scr}}=\kappa T$,
where $\kappa$ is a universal dimensionless coefficient. In an untwisted
two-dimensional CFT, the conformal map from the plane to the thermal
cylinder gives $\kappa=2\pi\Delta$ for the spatial correlator of
a scalar primary of scaling dimension $\Delta$ \cite{Cardy:1984epx}.
In higher dimensions, the universal coefficients $\kappa$ depend
on the dynamics and have been computed analytically in compactified
critical $O(N)$ models \cite{Chubukov:1993aau,Sachdev:1996ed}.

More generally, screening masses are encoded in the long-distance
behavior of thermal correlators, which can also be studied using the
thermal conformal bootstrap. This approach combines vacuum CFT data
with the Kubo-Martin-Schwinger condition to constrain thermal one-point
functions and correlators \cite{Iliesiu:2018fao,BarratScreeningMassInPrep,Iliesiu:2018zlz,Barrat:2025nvu,Barrat:2025wbi}.
Recent momentum-space and Polyakov formulations have further developed
this approach \cite{Guo:2026xyl,Barrat:2026jfg}.
In the three-dimensional Ising CFT, reconstructed thermal correlators
agree with Monte Carlo measurements within the convergence region
of the thermal OPE \cite{Iliesiu:2018zlz,Barrat:2025nvu,Barrat:2026jfg}.
More recently, the periodic screening gap has been estimated by matching thermal-bootstrap OPE data to a spectral representation~\cite{BarratScreeningMassInPrep}. Our results provide an independent Monte Carlo determination of this gap and extend the study to the $\mathbb{Z}_2$-twisted sector.

Away from criticality, finite-circle corrections to the screening
masses provide a nonperturbative probe of decompactified scattering.
In the massive disordered phase, consider the lightest
$\mathbb{Z}_{2}$-odd particle with decompactified
mass $m$. In the scaling limit, the dimensionless ratio $x=mL_{z}=m/T$
parametrizes the crossover between the critical compactification ($x\ll1$)
and the large-circle regime ($x\gg1$). In the latter, the periodic
and anti-periodic screening masses approach $m$ and $\sqrt{m^{2}+\left(\pi/L_{z}\right)^{2}}$
respectively, with exponentially small corrections from virtual particles
winding around the compact direction.

Lüscher's relation then expresses
these corrections in terms of the full decompactified forward scattering
amplitude, without assuming weak coupling \cite{Luscher:1985dn,Klassen:1990ub}.The resulting expansion probes the amplitude and its derivatives at the subthreshold forward point $(s,t,u)=(2m^{2},0,2m^{2})$. Related applications of finite-volume mass shifts to constrain scattering parameters have been discussed in the context of chiral perturbation theory \cite{ColangeloDurrHaefeli2005,ColangeloFuhrerLanz2010}. These quantities can be compared with S-matrix bootstrap bounds, which constrain scattering amplitudes using analyticity, crossing symmetry, and unitarity for identical $\mathbb{Z}_2$-odd scalars, assuming the absence of bound-state poles \cite{Chen:2022nym}.

We first determine the critical screening masses and their departure
from free-particle dispersion in sec.~\ref{sec:critical-screening}.
We then derive the large-circle corrections in both sectors, including
the momentum dependence introduced by the anti-periodic twist, as
detailed in section~\ref{ssec:wrapping-predictions}. The different
momentum dependence of the two sectors allows us to isolate the second
derivative of the forward scattering amplitude, yielding 
\[
\Lambda_{2,0}\equiv\frac{m^{3}}{2}\left.\frac{\partial^{2}\mathcal{M}(s,t)}{\partial s^{2}}\right|_{s=2m^{2},t=0}=0.60(21)_{\mathrm{fit}}(17)_{\mathrm{sys}}.
\]
Here $u=4m^{2}-s-t$. Joint fits to both sectors also determine the
amplitude itself, enabling a comparison with S-matrix bootstrap bounds
\[
\Lambda_{0,0}\equiv\mathcal{M}(2m^{2},0,2m^{2})/m=-20.11(22)_{\mathrm{fit}}(18)_{\mathrm{sys}}.
\]
The central estimate lies close to the lower boundary of the allowed
S-matrix bootstrap region, as discussed in section~\ref{sec:candidate-forward-systematics}.
We conclude by discussing the implications for the thermal conformal
bootstrap and possible extensions of the connection between finite-circle
corrections and S-matrix bootstrap constraints.

\paragraph*{Note added\protect \\
}

We also note the independent studies of \cite{BarratScreeningMassInPrep,SubirSecondMommentum}, which report related thermal correlation-length results and appeared concurrently with this work.

\section{Lattice setup and Monte Carlo}

We use the zero-field nearest-neighbour Ising model on an $L^{2}\times L_{z}$
lattice, with lattice spacing set to one and aspect ratio $q=L/L_{z}$,
\begin{equation}
Z_{b}(\beta)=\sum_{\{s_{i}=\pm1\}}\exp\!\left[\beta\sum_{\langle ij\rangle}J^{(b)}_{ij}s_{i}s_{j}\right],\qquad b=P,AP.
\end{equation}
 All bonds are positive in the periodic sector. In the anti-periodic
sector, bonds crossing a plane normal to $z$ are negative. A change
of spin variables moves this plane without changing the partition
function. The two large directions are periodic and have equal length
$L$. For the critical simulations, we use $\beta_{c}=0.221654626$(5)
\cite{Ferrenberg:2018zst}. Here $\beta$ is the classical Ising inverse
temperature. In the quantum theory, it tunes the relevant deformation,
while $L_{z}$ sets the inverse temperature.

\subsection{Monte Carlo sampling}

We use two complementary Monte Carlo algorithms: a high-temperature
worm algorithm for the periodic sector and Wolff single-cluster updates
for both boundary conditions.

\textbf{Worm algorithm.} The high-temperature worm algorithm \cite{Prokofev:2001ddj,Wolff:2008km}
samples configurations of binary bond occupations $n_{\ell}\in\{0,1\}$,
with weight $(\tanh\beta)^{\sum_{\ell}n_{\ell}}$, odd bond parity
at the two worm endpoints, and even parity elsewhere. When the endpoints
coincide, all sites have even parity and the configuration contributes
to the partition-function sector. Each update moves an endpoint and
toggles the traversed bond with a Metropolis acceptance probability.
To improve the sampling of the exponentially suppressed correlator
at large separations, we bias the endpoint-separation distribution
\cite{Wolff:2008km}. Related worm reweighting is used in the XY model
\cite{Hasenbusch:2025eno}. The projected correlator is reconstructed
as
\[
C_{P}(r)=\frac{\rho(r)H(r)}{N_{\mathrm{closed}}LL_{z}},
\]
where $H(r)$ is the endpoint histogram, $\rho(r)$ removes the sampling
bias, and $N_{\mathrm{closed}}$ counts configurations with coincident
endpoints. We accumulate the histogram after every attempted endpoint
move, grouping measurements into blocks containing a prescribed number
of moves.

\textbf{Wolff algorithm.} We use Wolff single-cluster updates \cite{Wolff:1988uh}
in both the periodic and anti-periodic sectors. A seed is chosen uniformly,
and neighbouring spins connected by a satisfied bond, $J^{(b)}_{ij}s_{i}s_{j}=1$,
are added to the cluster with probability $1-e^{-2\beta}$. Across
the negative-bond plane in the anti-periodic sector, satisfied bonds
connect opposite spins \cite{Weigel:2000ey}. The resulting cluster is flipped.

To improve statistical precision, we use an estimator that averages
analytically over cluster orientations \cite{Wolff:1990,Ruge:1994}. For a fixed bond configuration,
each cluster can be flipped independently, so spin pairs belonging
to different clusters do not contribute to the two-point function.
These signs are retained explicitly in the estimator. For the cluster
$\mathcal{C}$ selected by a Wolff update, define
\[
U_{\mathcal{C},\mathbf{k}}(x)=\sum_{(x,\mathbf{y})\in\mathcal{C}}s_{x,\mathbf{y}}e^{i\mathbf{k}\cdot\mathbf{y}}.
\]
The projected correlator is then estimated as
\[
C_{b,\mathbf{k}}(r)=\frac{1}{LL_{z}}\left\langle \frac{1}{|\mathcal{C}|}\sum^{L-1}_{x=0}\operatorname{Re}\left[U_{\mathcal{C},\mathbf{k}}(x+r)U_{\mathcal{C},\mathbf{k}}(x)^{*}\right]\right\rangle .
\]
Since a uniformly chosen seed selects a cluster with probability proportional
to its size, the factor $1/|\mathcal{C}|$ compensates for this sampling
bias.

We measure the correlator after every cluster update. Each measurement
block contains a fixed number of updates. We choose this number from
the target number of sweeps and the mean cluster size measured during
thermalization or preceding blocks. We compare the first and second
halves of each independent chain and, for Wolff simulations, also
compare chains initialized from ordered and random configurations.

In the periodic sector, we combine the two algorithms. At each geometry,
independent chains are averaged within each algorithm, and the resulting
mean correlators are combined using inverse-variance weights at each
separation. The Wolff estimator generally dominates
at short distances, while the biased worm estimator is more precise
at large separations. For example, at $\beta=0.219229978626$, $L_{z}=44$,
and $q=12$, the Wolff estimator contributes $97.7\%$ of the weight
at $r=6$, but only $1.7\%$ at $r=120$.

\subsection{Correlation functions }\label{ssec:screening-mass-extraction}

Quantizing along a large direction, chosen as $x$, gives a transfer
Hamiltonian $H_{b}$ on $S^{1}_{L}\times S^{1}_{L_{z}}$. We define
the dimensionless screening mass by 
\begin{equation}
\kappa_{b}(L,L_{z})\equiv L_{z}(E_{b,\sigma}-E_{b,0}),
\end{equation}
 where $E_{b,\sigma}$ is the lowest energy coupled to the $\mathbb{Z}_{2}$-odd
spin operator.\footnote{We checked numerically that the even-sector states are much heavier
than the odd-sector states. In the decompactified disordered phase,
app.~\ref{app:bound_state} also excludes even-sector
states below the two-particle threshold.}

We project the spin field over the transverse directions onto the
lowest allowed momentum $\mathbf{k}=(k_{y},k_{z})$: $\mathbf{k}_{P}=(0,0)$
or $\mathbf{k}_{AP}=(0,\pi/L_{z})$. With $\mathbf{y}=(y,z)$, the
spatially  integrated operator and correlator are 
\begin{equation}
\begin{aligned}W_{b,\mathbf{k}}(x) & =\frac{1}{LL_{z}}\sum_{\mathbf{y}}e^{i\mathbf{k}\cdot\mathbf{y}}s_{x,\mathbf{y}},\\
C_{b,\mathbf{k}}(x) & =\frac{1}{L}\sum_{x^{\prime}}\operatorname{Re}\langle W_{b,\mathbf{k}}(x^{\prime}+x)W_{b,\mathbf{k}}(x^{\prime})^{*}\rangle.
\end{aligned}
\end{equation}
 The transverse sum improves the signal-to-noise ratio, while the
momentum projection eliminates contributions from states with other
transverse momenta, reducing excited-state contamination. 

The projected spin correlator admits the transfer-matrix representation
\[
C_{b,\mathbf{k}}(x)=\frac{1}{Z_{b}}\sum_{n,j}e^{-E_{n,b}(L-x)-E_{j,b}x}|\langle n,b|W_{b,\mathbf{k}}|j,b\rangle|^{2}.
\]
To express the leading contribution in terms of a one-particle form
factor, define
\[
\begin{aligned}W_{b,\mathbf{k}}(x) & =\frac{1}{LL_{z}}\int^{L}_{0}dy\int^{L_{z}}_{0}dz\,e^{i\mathbf{k}\cdot(y,z)}\sigma(x,y,z),\\
F_{b}(0;L_{z}) & \simeq\sqrt{2\kappa_{b}LL_{z}}\,\langle0,b|W_{b,\mathbf{k}}(0)|p_{y}=0,b\rangle,\qquad\mathbf{k}=\left(0,\frac{\theta_{b}}{L_{z}}\right).
\end{aligned}
\]
where $\theta_{P}=0$ and $\theta_{AP}=\pi$.{} Inserting
the wall operator into the spectral sum gives
\[
\begin{aligned}C_{b,\mathbf{k}}(x) & =\frac{1}{Z_{b}L^{2}L^{2}_{z}}\sum_{n,j}e^{-E_{n,b}(L-x)-E_{j,b}x}\\
 & \quad\times\left|\int^{L}_{0}dy\int^{L_{z}}_{0}dz\,e^{i\mathbf{k}\cdot(y,z)}\langle n,b|\sigma(0,y,z)|j,b\rangle\right|^{2}.
\end{aligned}
\]

The Fourier projection selects $p_{y}=0$ and the
compact mode $k_{z,b}=\theta_{b}/L_{z}$. The form factor uses the
relativistic normalization $\langle p^{\prime}_{y},b|p_{y},b\rangle=2E_{p_{y},b}(2\pi)\delta(p_{y}-p^{\prime}_{y})$.
Retaining the vacuum and the lowest spin-coupled state gives, up to
finite-$L$ corrections,
\begin{equation}
C_{b}(x)=\frac{|F_{b}(0;L_{z})|^{2}}{2\kappa_{b}LL_{z}}\left[e^{-\kappa_{b}x/L_{z}}+e^{-\kappa_{b}(L-x)/L_{z}}\right]+\cdots.\label{eq:fitform}
\end{equation}

At criticality, scaling implies $F_{b}(0;L_{z})=L^{1-\Delta_{\sigma}}_{z}f_{b}(0)$,
yielding
\begin{equation}
C_{b}(x)=\frac{L^{-2\Delta_{\sigma}}_{z}}{q}\frac{|f_{b}(0)|^{2}}{2\kappa_{b}}\left[e^{-\kappa_{b}x/L_{z}}+e^{-\kappa_{b}(L-x)/L_{z}}\right]+\cdots,\qquad q=\frac{L}{L_{z}}.\label{eq:rescaling}
\end{equation}
Higher excited states and nonvacuum contributions to the trace are
suppressed at large separations and large $q$, respectively.

\section{Critical screening gaps }\label{sec:critical-screening}

\begin{figure}[t]
\centering\includegraphics[width=1\textwidth]{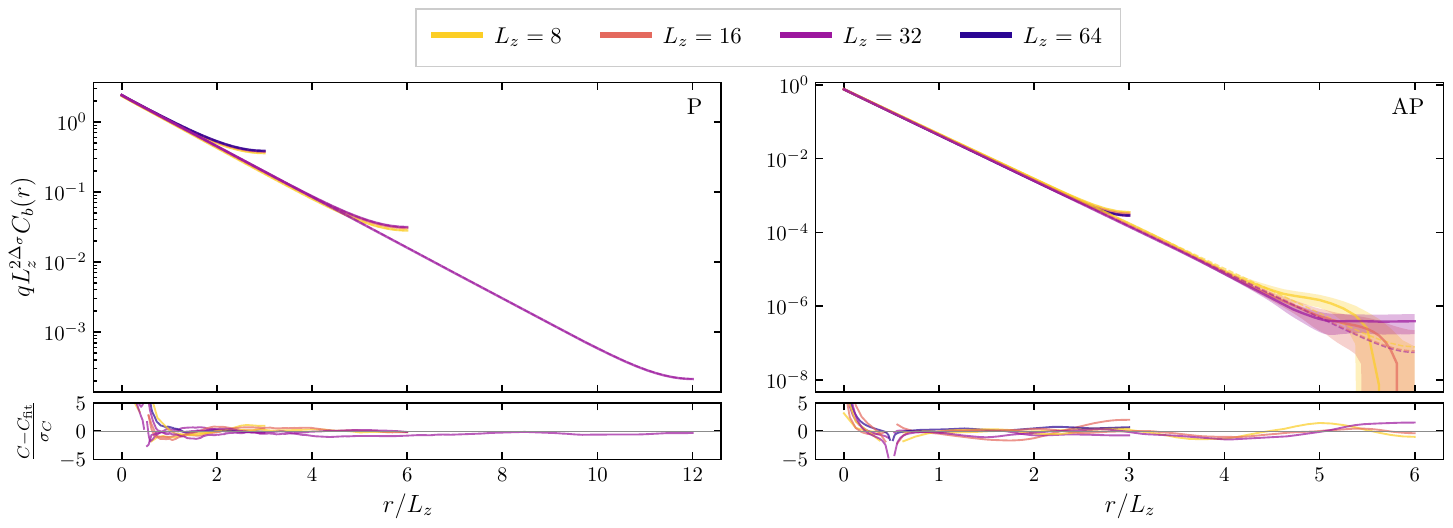}\caption{Monte Carlo estimates of the projected periodic and anti-periodic
spin correlators, rescaled as $qL^{2\Delta_{\sigma}}_{z}C_{b}(r)$
and plotted against $r/L_{z}$. The lower panels show fit residuals
normalized by their pointwise statistical uncertainties. }
\label{fig:representative-decays}
\end{figure}

At criticality, the compact circumference $L_{z}$ sets the overall
scale of the screening spectrum, while the aspect ratio $q=L/L_{z}$
controls finite-size effects. We determine the dimensionless gaps
$\kappa_{P}$ and $\kappa_{AP}$ of the lowest spin-coupled states
by extrapolating measurements to infinite $L_{z}$ and $q$. As predicted
by the scaling form in eq.~\eqref{eq:rescaling}, the rescaled correlators
$qL^{2\Delta_{\sigma}}_{z}C_{b}(r)$ approach universal functions
of $r/L_{z}$ at fixed $q$, as illustrated in fig.~\ref{fig:representative-decays}.
We use $\Delta_{\sigma}=0.518148806(24)$ \cite{Chang:2024whx}.

We extract the screening masses by fitting eq. \eqref{eq:fitform},
accounting for correlations between separations. We select the lower
fit limit by progressively excluding short-distance data until the
fitted mass stabilizes. The upper limit is restricted to $r\leq L/2$
and to a contiguous interval satisfying $C(r)/\sigma_{C}(r)\geq3$.
We further restrict the interval when including the noisy or correlated
tail destabilizes the fit.

Table~\ref{tab:critical-primary} lists the measured screening gaps
at each $L_{z}$ and $q$. To obtain their continuum and infinite-volume
values, we take the successive limits
\begin{equation}
\kappa_{b}(q)=\lim_{L_{z}\to\infty}\kappa_{b}(q,L_{z}),\qquad\kappa^{*}_{b}=\lim_{q\to\infty}\kappa_{b}(q).
\end{equation}
The first limit removes lattice effects at fixed aspect ratio, while
the second gives the slab geometry $\mathbb{R}^{2}\times S^{1}$.
For $q=3$, the fitted masses are unstable under
changes of the lower fit limit. We show these points only to illustrate
the $q$-dependence and exclude them from the final extrapolation.

\subsection{Infinite slab critical screening gaps}

Figure~\ref{fig:critical-twist-cutoff} shows the dimensionless critical
gaps at fixed aspect ratio. We first extrapolate to the continuum
limit using
\begin{equation}
\kappa_{b}(L_{z},q)=\kappa_{b}(q)+a_{b}(q)L^{-\omega}_{z}+b_{b}(q)L^{-2}_{z},\label{eq:critical-kappa-scaling}
\end{equation}
where $\omega$ is the leading irrelevant exponent, with $\omega=\Delta_{\epsilon^{\prime}}-3\mathrel{=}0.82951(61)$
obtained under the spectral assumptions of \cite{Reehorst:2021hmp}.
The $L^{-2}_{z}$ term accounts for quadratic lattice corrections.
Replacing it with the subleading scaling correction $L^{-2\omega}_{z}$
\cite{Hasenbusch:2010hkh} gives comparably good fits. We estimate the
systematic uncertainty by varying this correction and excluding the
smallest circumference, $L_{z}=8$, and taking
the largest resulting shift. 

The continuum estimates $\kappa_{b}(q)$ vary only weakly between
$q=6$ and $q=24$, particularly in the anti-periodic sector.{}
The residual dependence on $q$ comes from virtual particles winding
around an extended direction of length $L=qL_{z}$. Using the gap
$\kappa^{*}_{b}/L_{z}$ of the corresponding compactified sector,
the single-particle contribution is
\[
\begin{aligned}\left.\delta\kappa_{b}(q)\right|_{F} & \equiv\left.\bigl(\kappa_{b}(q)-\kappa^{*}_{b}\bigr)\right|_{F}=\int^{\infty}_{-\infty}\frac{d\theta}{2\pi}\,\mathcal{H}_{b}(\theta)e^{-\kappa^{*}_{b}q\cosh\theta}.\end{aligned}
\]
Here $\theta$ parametrizes the virtual momentum, and $\mathcal{H}_{b}$
contains its forward scattering amplitude and the propagator-pole
weight \cite{Luscher:1985dn,Klassen:1990ub}. At large $q$,
the integral is dominated by $\theta\simeq0$. Expanding $\cosh\theta=1+\theta^{2}/2+\cdots$
gives
\[
\left.\delta\kappa_{b}(q)\right|_{F}\sim\frac{e^{-\kappa^{*}_{b}q}}{\sqrt{2\pi\kappa^{*}_{b}q}}\left[\mathcal{H}_{b}(0)+\frac{\mathcal{H}^{\prime\prime}_{b}(0)/2-\mathcal{H}_{b}(0)/8}{\kappa^{*}_{b}q}+O\bigl((\kappa^{*}_{b}q)^{-2}\bigr)\right].
\]
The factor $q^{-1/2}$ therefore comes from the remaining virtual-momentum
integral.

Thus, we extrapolate to the slab limit using
\begin{equation}
\kappa_{b}(q)=\kappa^{*}_{b}+A_{b}\frac{e^{-\kappa^{*}_{b}q}}{\sqrt{q}}+O\left(\frac{e^{-\kappa^{*}_{b}q}}{q^{3/2}}\right).\label{eq:critical-finite-q-fit}
\end{equation}
 Figure~\ref{fig:critical-finite-q} shows the fits. We obtain
\begin{equation}
\kappa^{*}_{P}=0.8306(10)_{\mathrm{stat}}(5)_{\mathrm{sys}},\qquad\kappa^{*}_{AP}=2.8663(9)_{\mathrm{stat}}(28)_{\text{sys}}.
\end{equation}
The $q=3$ estimates are excluded, as is the periodic $q=24$ estimate,
whose continuum extrapolation is limited to $L_{z}\leq32$. The periodic
slab extrapolation therefore uses only $q=6$ and $12$, so the assumed
finite-$q$ dependence cannot be independently tested. Nevertheless,
the correction from $q=12$ to $q\to\infty$ is only $1.2\times10^{-5}$,
negligible compared with the quoted uncertainties. The periodic $q=24$
measurements are also consistent with those at $q=12$, supporting
the smallness of residual finite-$q$ effects.

Our periodic critical gap is compatible with the thermal-bootstrap estimates $\kappa_{\rm P}^{\rm TB}=0.82(4)$ and $0.79(8)$~\cite{BarratScreeningMassInPrep}, obtained using the thermal OPE data of \cite{Iliesiu:2018zlz,Barrat:2025wbi}, respectively, and with the independent Monte Carlo determination $\kappa_{\rm P}^{\rm MC}=0.834(9)$~\cite{BarratScreeningMassInPrep}. For comparison, the second-moment correlation length gives $L_z/\xi_{\rm 2nd}=0.8357(9)$~\cite{SubirSecondMommentum}. Spectral positivity implies $\xi_{\rm 2nd}\leq\xi_{\rm exp}$, and hence $L_z/\xi_{\rm 2nd}\geq\kappa_{\rm P}^{*}$ in the continuum limit, consistent with the observed ordering.

The exact periodic and anti-periodic gaps of the critical three-dimensional
$O(N)$ model at $N=\infty$ are \cite{Chubukov:1993aau,Chamati2008FiniteSize}
\[
\kappa^{N=\infty}_{P}=2\log\frac{1+\sqrt{5}}{2}\simeq0.9624,\qquad\kappa^{N=\infty}_{AP}=\frac{\pi\sqrt{5}}{3}\simeq2.3416.
\]
These are respectively larger and smaller than our Ising results.
The anti-periodic condition acts on all $N$ field components, and
this large-$N$ limit describes a different theory from $N=1$ Ising.
A finite-$N$ $\epsilon$-expansion of the critical periodic gap is
also available \cite{Sachdev:1996ed}, but the low-order result
is not quantitatively reliable for $N=1$ in three dimensions.

\begin{table}[p]
\centering
\setlength{\tabcolsep}{0.9pt}%
\begin{tabular}{rrrrrrrrrrr}
\toprule 
{\footnotesize$q$}  & {\footnotesize$L_{z}$}  & {\footnotesize$8$}  & {\footnotesize$12$}  & {\footnotesize$16$}  & {\footnotesize$24$}  & {\footnotesize$32$}  & {\footnotesize$40$}  & {\footnotesize$48$}  & {\footnotesize$64$}  & {\footnotesize$\infty$}\tabularnewline
\midrule 
{\footnotesize$3$}  & {\footnotesize$\kappa_{P}$}  & {\footnotesize$0.911(2)^{\dagger}$}  & {\footnotesize -{}-}  & {\footnotesize$0.900(2)$}  & {\footnotesize -{}-}  & {\footnotesize$0.898(2)$}  & {\footnotesize -{}-}  & {\footnotesize -{}-}  & {\footnotesize$0.890(4)^{\dagger}$}  & {\footnotesize$0.8910(58)^{\dagger}$}\tabularnewline
 & {\footnotesize$\kappa_{AP}$}  & {\footnotesize$2.797(4)$}  & {\footnotesize -{}-}  & {\footnotesize$2.840(3)$}  & {\footnotesize -{}-}  & {\footnotesize$2.856(3)$}  & {\footnotesize -{}-}  & {\footnotesize -{}-}  & {\footnotesize$2.862(2)$}  & {\footnotesize$2.8698(45)^{\dagger}$}\tabularnewline
\cmidrule{1-10}
{\footnotesize$6$}  & {\footnotesize$\kappa_{P}$}  & {\footnotesize$0.8555(8)$}  & {\footnotesize$0.851(2)$}  & {\footnotesize$0.8428(7)$}  & {\footnotesize$0.840(2)$}  & {\footnotesize$0.8388(7)$}  & {\footnotesize$0.833(2)$}  & {\footnotesize$0.838(2)$}  & {\footnotesize$0.8358(9)$}  & {\footnotesize$0.8331(14)$}\tabularnewline
 & {\footnotesize$\kappa_{AP}$}  & {\footnotesize$2.8004(16)$}  & {\footnotesize$2.8314(15)$}  & {\footnotesize$2.8431(10)$}  & {\footnotesize$2.8529(16)$}  & {\footnotesize$2.8558(11)$}  & {\footnotesize$2.8566(14)$}  & {\footnotesize$2.8627(15)$}  & {\footnotesize$2.8599(10)$}  & {\footnotesize$2.8643(16)$}\tabularnewline
\cmidrule{1-10}
{\footnotesize$12$}  & {\footnotesize$\kappa_{P}$}  & {\footnotesize$0.8512(3)$}  & {\footnotesize$0.8437(7)$}  & {\footnotesize$0.8397(3)$}  & {\footnotesize$0.8363(10)$}  & {\footnotesize$0.8359(3)$}  & {\footnotesize$0.8324(9)$}  & {\footnotesize$0.8329(9)$}  & {\footnotesize -{}-}  & {\footnotesize$0.8306(10)$}\tabularnewline
 & {\footnotesize$\kappa_{AP}$}  & {\footnotesize$2.7988(7)$}  & {\footnotesize$2.8297(8)$}  & {\footnotesize$2.8402(6)$}  & {\footnotesize$2.8498(18)$}  & {\footnotesize$2.8553(5)$}  & {\footnotesize$2.8565(9)$}  & {\footnotesize$2.8589(7)$}  & {\footnotesize -{}-}  & {\footnotesize$2.8662(13)$}\tabularnewline
\cmidrule{1-10}
{\footnotesize$24$}  & {\footnotesize$\kappa_{P}$}  & {\footnotesize$0.8514(3)$}  & {\footnotesize$0.8442(5)$}  & {\footnotesize$0.8405(5)$}  & {\footnotesize$0.8359(7)$}  & {\footnotesize$0.8346(9)$}  & {\footnotesize -{}-}  & {\footnotesize -{}-}  & {\footnotesize -{}-}  & {\footnotesize$0.8271(25)$}\tabularnewline
 & {\footnotesize$\kappa_{AP}$}  & {\footnotesize$2.7998(5)$}  & {\footnotesize$2.8291(4)$}  & {\footnotesize$2.8420(5)$}  & {\footnotesize$2.8507(5)$}  & {\footnotesize$2.8554(5)$}  & {\footnotesize -{}-}  & {\footnotesize -{}-}  & {\footnotesize -{}-}  & {\footnotesize$2.8664(14)$}\tabularnewline
\bottomrule
\end{tabular}

\caption{Critical dimensionless screening gaps. The last column gives the $L_{z}\to\infty$
extrapolation at fixed $q$, obtained using eq.~\eqref{eq:critical-kappa-scaling}.
Daggers flag the $q=3$ results affected by fit-window instability.}
\label{tab:critical-primary}

\vspace{0.5em}
 \includegraphics[width=0.92\textwidth]{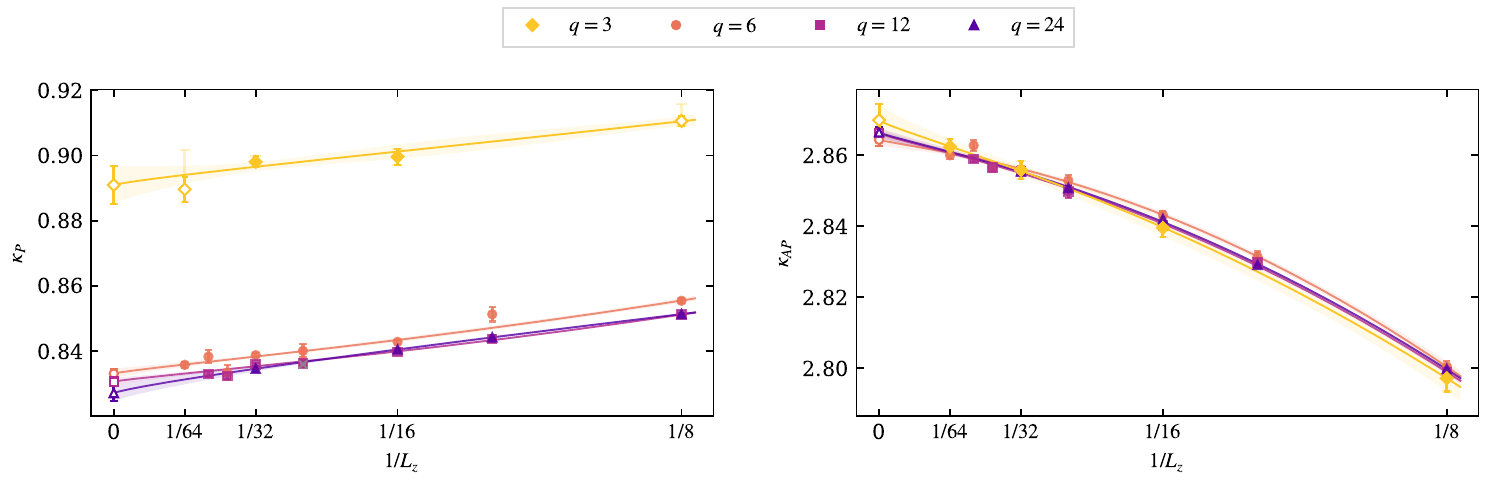}
\captionsetup{type=figure}\caption{Critical screening masses versus $1/L_{z}$ at $q=3,6,12,24$. Curves
show the fits to eq.~\eqref{eq:critical-kappa-scaling}.~ }
\label{fig:critical-twist-cutoff} \vspace{0.8em}

\includegraphics[width=0.92\textwidth]{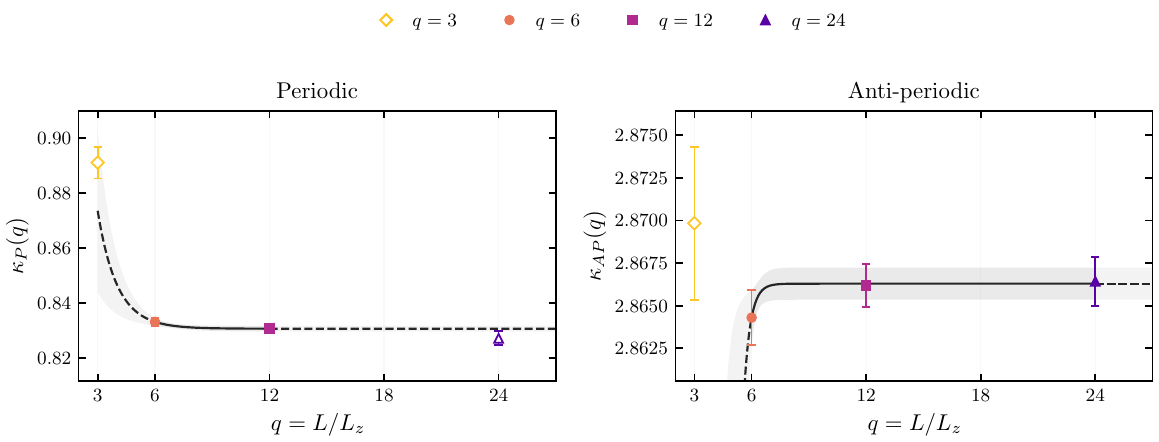}

\caption{Critical gaps extrapolated to the slab limit using eq. \eqref{eq:critical-finite-q-fit}.
Filled points enter the fits, while open points are for visual reference
only. Dashed curves extrapolate the fit outside the fitted range.
Bands show propagated fit errors.}
\label{fig:critical-finite-q}
\end{table}

To quantify the departure from free bosonic-particle dispersion, we
consider the squared-mass difference
\[
\Delta^{\mathrm{CFT}}_{\mathrm{tw}}(0)\equiv\kappa^{2}_{AP}-\kappa^{2}_{P}-\pi^{2}=-2.344(6)_{\text{stat}}(17)_{\text{\ensuremath{\mathrm{sys}}}}.
\]
For a free bosonic particle, changing from periodic to anti-periodic
boundary conditions shifts the lowest allowed compact momentum from
$0$ to $\pi/L_{z}$, giving $\kappa^{2}_{AP}=\kappa^{2}_{P}+\pi^{2}$.
The measured negative difference shows that the anti-periodic gap
lies below this free-dispersion reference. However, a nonzero difference
does not necessarily imply dynamical interactions. In the two-dimensional
Ising model, whose scaling limit admits a free Majorana description,
the spin operator connects fermionic sectors with different vacuum
energies, producing a nonzero analogous difference, as shown in appendix~\ref{sec:ising2d}.
In the massive three-dimensional theory, the relation to dynamical
scattering is established more directly through the large-circumference
corrections discussed in sec.~\ref{ssec:massive-crossover}. 

\section{Massive screening and decompactified scattering }\label{ssec:massive-crossover}

We now consider the screening spectrum in the massive
disordered phase, $\beta<\beta_{c}$.\footnote{In the ordered phase, anti-periodic boundary conditions
induce a fluctuating domain wall. Its effective string description
and the effects of its fluctuations on the asymptotic behaviour of
bulk spin correlators are studied in \cite{Lima:2025sqa,Lopes:2026erz}.}{} Let $m$ denote the decompactified mass of the
lightest $\mathbb{Z}_{2}$-odd particle. The scaling limit $\beta\to\beta^{-}_{c}$
and $L_{z}\to\infty$ at fixed $x\equiv mL_{z}=m/T$ defines the massive
deformation of the Ising CFT on $\mathbb{R}^{2}\times S^{1}$. Since
$m$ sets the scale of the decompactified theory, the dimensionless
screening gaps $\kappa_{b}(x)$ depend only on $x$, approaching their
critical values as $x\to0$.

\begin{figure}[t]
\centering\includegraphics[width=1\linewidth]{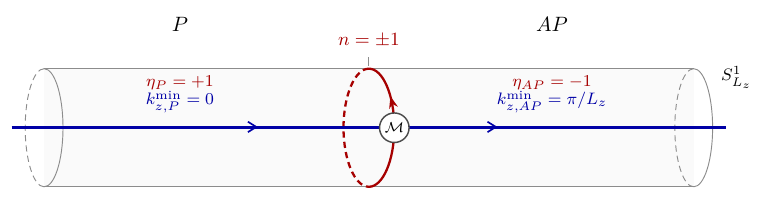}
\caption{Leading single-particle winding contribution to the screening mass.
The external state (blue) propagates along a noncompact direction,
while a virtual $\mathbb{Z}_{2}$-odd particle (red) winds around
the compact circle. Their interaction is described by the decompactified
forward scattering amplitude $\mathcal{M}$. The diagram applies to
either periodic or anti-periodic boundary conditions, with different
winding phases and lowest allowed compact momenta.}
\label{fig:winding-mechanism} 
\end{figure}

At large circumference, $x\gg1$, the screening masses approach the
energies of a particle with the lowest compact momentum allowed by
each boundary condition, $p_{z,b}=\theta_{b}/L_{z}$. Their dimensionless
large-$x$ limits are therefore $\kappa_{P}=x$ and $\kappa_{AP}=\sqrt{x^{2}+\pi^{2}}$.
We define the corresponding squared-mass shifts by
\begin{equation}
\delta\kappa^{2}_{P}=\kappa^{2}_{P}-x^{2},\qquad\delta\kappa^{2}_{AP}=\kappa^{2}_{AP}-x^{2}-\pi^{2}.
\end{equation}
The mass $m$ already includes the infinite-volume interaction effects,
so these subtractions isolate the corrections due to compactification.
At large $x$, the leading corrections are exponentially suppressed
and arise from virtual particles winding around the compact direction,
as illustrated in fig.~\ref{fig:winding-mechanism}. Lüscher's relation
expresses these corrections in terms of the decompactified
scattering amplitude~\cite{Luscher:1985dn,Klassen:1990ub}.
We first illustrate the winding mechanism through the one-loop finite-volume
mass correction in a massive scalar theory with quartic interaction~\cite{Fucci:2017weg},
then derive the large-circumference expansion in terms of the full
forward amplitude. 

\subsection{Perturbative example}

Consider a massive scalar theory with Euclidean Lagrangian
\begin{equation}
\mathcal{L}_{E}=\frac{1}{2}(\partial\phi)^{2}+\frac{1}{2}m^{2}\phi^{2}+\frac{\lambda_{4}}{4!}\phi^{4}.
\end{equation}
Here $m>0$ is the renormalized decompactified infinite-volume pole
mass, and $\lambda_{4}$ is the quartic coupling. The
three-dimensional $\phi^{4}$ theory has the same continuum scaling
limit as the Ising model. Here its weak-coupling expansion serves
only to illustrate the winding mechanism. At first order in $\lambda_{4}$,
the tadpole self-energy is independent of the external momentum. Subtracting
its infinite-volume contribution removes the ultraviolet divergence
and isolates the finite-circle correction to the squared screening
mass,
\begin{equation}
\delta\kappa^{2}_{b}=\frac{\lambda_{4}L^{2}_{z}}{2}\left[\frac{1}{L_{z}}\sum_{k_{z}}\int\frac{d^{2}q_{\perp}}{(2\pi)^{2}}\frac{1}{q^{2}_{\perp}+k^{2}_{z}+m^{2}}-\int\frac{d^{3}q}{(2\pi)^{3}}\frac{1}{q^{2}+m^{2}}\right].
\end{equation}

The compact momenta are $k_{z}=(2\pi j+\theta_{b})/L_{z}$, with $j\in\mathbb{Z}$.
Poisson resummation expresses the discrete momentum sum as a sum over
images of the infinite-volume propagator, 
\begin{equation}
\frac{1}{L_{z}}\sum_{j\in\mathbb{Z}}f\left(\frac{2\pi j+\theta_{b}}{L_{z}}\right)=\sum_{n\in\mathbb{Z}}e^{-in\theta_{b}}\int\frac{dq_{z}}{2\pi}\,e^{inL_{z}q_{z}}f(q_{z}).
\end{equation}
 The $n=0$ term reproduces the infinite-volume integral and cancels
in the subtraction. Each remaining term corresponds to a virtual particle
winding $n$ times around the compact direction, acquiring a phase
$e^{-in\theta_{b}}$ from the boundary condition. Using the three-dimensional
decompactified propagator, 
\begin{equation}
G_{\infty}(r)=\int\frac{d^{3}q}{(2\pi)^{3}}\frac{e^{i\mathbf{q}\cdot\mathbf{r}}}{q^{2}+m^{2}}=\frac{e^{-mr}}{4\pi r},
\end{equation}
 we obtain 
\begin{equation}
\delta\kappa^{2}_{b}=\frac{\lambda_{4}x^{2}}{2m^{2}}\sum_{n\neq0}\eta^{n}_{b}G_{\infty}(|n|L_{z})=-\frac{\lambda_{4}x}{4\pi m}\log(1-\eta_{b}e^{-x}),\qquad\eta_{P}=1,\quad\eta_{AP}=-1.
\end{equation}

At large $x$, the shortest windings, $n=\pm1$, dominate, giving
$\delta\kappa^{2}_{b}\sim\eta_{b}\lambda_{4}L_{z}e^{-x}/(4\pi)$.
The opposite signs of the leading corrections in the two sectors follow
from their winding phases, while even windings contribute with the
same sign.

\subsection{The nonperturbative Lüscher relation }\label{ssec:twisted-luscher}

The large-circle expansion does not require weak coupling. We adapt the single-particle winding construction \cite{Luscher:1985dn,Klassen:1990ub,Bajnok2018Moving} to the Ising twist, using the treatment of twisted boundary conditions in \cite{Sachrajda:2004mi,Colangelo:2016wgs}. We adopt the relativistic
normalization
\begin{align}
\langle\mathbf{p}^{\prime}|\mathbf{p}\rangle & =2E_{\mathbf{p}}(2\pi)^{2}\delta^{(2)}(\mathbf{p}^{\prime}-\mathbf{p}),\hfill & \langle f|(S-1)|i\rangle_{\mathrm{conn}}=i(2\pi)^{3}\delta^{(3)}(P_{f}-P_{i})\mathcal{M}(s,t,u).
\end{align}
We parametrize the forward amplitude by the crossing variable $\nu=(s-u)/(4m)$,
\begin{equation}
\mathcal{A}(\nu)=\mathcal{M}(2m^{2}+2m\nu,0,2m^{2}-2m\nu).
\end{equation}
For the quartic example of the previous subsection, $\mathcal{A}(\nu)=-\lambda_{4}$
at tree level.

The leading single-particle winding contribution is obtained from
the pole of the winding propagator.{} Poisson resummation
has replaced the discrete compact momentum by a continuous integration
variable and an integer winding number. Closing the $q_{z}$ contour
in the upper half-plane for $n>0$ and in the lower half-plane for
$n<0$ gives
\begin{equation}
\int\frac{dq_{z}}{2\pi}\frac{e^{inL_{z}q_{z}}}{q^{2}_{z}+\omega^{2}_{q}}=\frac{e^{-|n|L_{z}\omega_{q}}}{2\omega_{q}},\qquad\omega_{q}=\sqrt{m^{2}+q^{2}_{0}+q^{2}_{y}}.
\end{equation}
The residue puts the winding particle on shell, leaving the full infinite-volume
forward scattering amplitude describing its interaction with the external
particle.

Writing $p_{b}=\theta_{b}/L_{z}$ and $E^{(0)}_{b}=\sqrt{m^{2}+p^{2}_{b}}$,
the external Euclidean momentum is $(iE^{(0)}_{b},0,p_{b})$, while
the two winding poles have momenta $(q_{0},q_{y},in\omega_{q})$
with $n=\pm1$. The on-shell relation $s-u=-4p_{E}\cdot q_{E}$
determines the crossing variable $\nu_{b,n}$.
The shortest-winding contribution is then
\begin{equation}
\left.\delta\kappa^{2}_{b}\right|_{F}=-\frac{L^{2}_{z}}{4}\sum_{n=\pm1}\eta^{n}_{b}\int\frac{dq_{0}\,dq_{y}}{(2\pi)^{2}}\frac{e^{-L_{z}\omega_{q}}}{\omega_{q}}\mathcal{A}(\nu_{b,n}),
\end{equation}
 with 
\begin{equation}
\nu_{b,n}=-\frac{i}{m}\left(E^{(0)}_{b}q_{0}+np_{b}\omega_{q}\right)=-i\begin{cases}
q_{0} & b=P,\\
\sqrt{1+\frac{\pi^{2}}{x^{2}}}q_{0}+n\frac{\pi}{x}\omega_{q}, & b=AP.
\end{cases}
\end{equation}
Here $F$ denotes the single-particle winding contribution, and $\eta_{P}=1$,
$\eta_{AP}=-1$ are the winding phases.{} In the periodic
sector, the lowest external momentum along the compact direction vanishes,
and the two winding directions are equivalent. In the anti-periodic
sector, the nonzero external momentum modifies the argument of the
forward amplitude, producing additional subleading corrections at
large circumference.

\subsubsection{Predictions at large circumference }\label{ssec:wrapping-predictions}

For $x\gg1$, the factor $e^{-L_{z}\omega_{q}}$ localizes the winding
integral to momenta $q_{0},q_{y}=O(m/\sqrt{x})$. We introduce the
normalized winding average
\begin{equation}
\langle f\rangle_{K}\equiv\frac{1}{I_{0}}\int\frac{dq_{0}\,dq_{y}}{(2\pi)^{2}}\frac{e^{-L_{z}\omega_{q}}}{\omega_{q}}f(q_{0},q_{y}),\qquad I_{0}\equiv\int\frac{dq_{0}\,dq_{y}}{(2\pi)^{2}}\frac{e^{-L_{z}\omega_{q}}}{\omega_{q}}=\frac{e^{-x}}{2\pi L_{z}},
\end{equation}
where the normalization follows from polar coordinates and $qdq=\omega_{q}d\omega_{q}$.
The two shortest windings then contribute
\begin{equation}
\left.\delta\kappa^{2}_{b}\right|_{F}=-\frac{\eta_{b}L^{2}_{z}}{2}I_{0}\left\langle \frac{1}{2}\sum_{n=\pm1}\mathcal{A}(\nu_{b,n})\right\rangle _{K}.
\end{equation}

Since $\nu_{b,n}\to0$ as $x\to\infty$, the large-circumference
expansion probes the forward amplitude near the subthreshold point
$(s,t,u)=(2m^{2},0,2m^{2})$. Assuming analyticity near this point,
crossing symmetry gives $\mathcal{A}(-\nu)=\mathcal{A}(\nu)$, so
\begin{equation}
\mathcal{A}(\nu)=\mathcal{A}(0)+\frac{\mathcal{A}^{\prime\prime}(0)}{2}\nu^{2}+\frac{\mathcal{A}^{(4)}(0)}{24}\nu^{4}+O(\nu^{6}).
\end{equation}
The required winding-kernel moments follow from rotational symmetry
in the $(q_{0},q_{y})$ plane:
\begin{equation}
\begin{aligned}\langle q^{2}_{0}\rangle_{K} & =m^{2}\left(\frac{1}{x}+\frac{1}{x^{2}}\right),\qquad\langle\omega^{2}_{q}\rangle_{K}=m^{2}\left(1+\frac{2}{x}+\frac{2}{x^{2}}\right), & \langle q^{4}_{0}\rangle_{K}=\frac{3m^{4}}{x^{2}}+O(x^{-3}).\end{aligned}
\end{equation}
Averaging over the two winding orientations eliminates terms odd in
$n$.{} Thus,
\begin{equation}
\begin{aligned}\frac{1}{2}\sum_{n=\pm1}\langle\nu^{2}_{P,n}\rangle_{K} & =-m^{2}\left(\frac{1}{x}+\frac{1}{x^{2}}\right),\\
\frac{1}{2}\sum_{n=\pm1}\langle\nu^{2}_{AP,n}\rangle_{K} & =-m^{2}\left(\frac{1}{x}+\frac{1+\pi^{2}}{x^{2}}\right)+O(x^{-3}),\\
\frac{1}{2}\sum_{n=\pm1}\langle\nu^{4}_{b,n}\rangle_{K} & =\frac{3m^{4}}{x^{2}}+\frac{m^{4}(9+6\theta^{2}_{b})}{x^{3}}+O(x^{-4}).
\end{aligned}
\end{equation}

The difference between the sectors first appears at order $1/x^{2}$
in the quadratic moment, due to the nonzero compact momentum of the
anti-periodic state. Substituting these moments into the forward-amplitude
expansion gives
\begin{equation}
\eta_{b}\frac{e^{x}}{2x}\left.\delta\kappa^{2}_{b}\right|_{F}=c_{0}+\frac{c_{1}}{x}+\frac{c_{2,b}}{x^{2}}+O(x^{-3}),\label{eq:shortest-winding-expansion}
\end{equation}
where
\begin{equation}
c_{0}=-\frac{\mathcal{A}(0)}{8\pi m},\qquad c_{1}=\frac{m\mathcal{A}^{\prime\prime}(0)}{16\pi},
\end{equation}
and
\begin{equation}
c_{2,P}=c_{1}-\frac{m^{3}\mathcal{A}^{(4)}(0)}{64\pi},\qquad c_{2,AP}=c_{2,P}+\pi^{2}c_{1}.\label{eq:amplitude-coefficients}
\end{equation}

Thus,  up to the opposite winding
signs, the two sectors share the leading coefficient $c_{0}$ and
the first correction $c_{1}$. This relation allows the second derivative
of the forward amplitude to be isolated by comparing the two sectors.
The four-derivative interaction studied in app.~\ref{sec:derivative-check}
provides an independent perturbative check, giving $c_{1}=-\lambda_{\partial}m^{3}/(4\pi)$.

At leading order, the mass shifts satisfy
\begin{equation}
\kappa_{P}-x\sim c_{0}e^{-x},\qquad\delta\kappa^{2}_{AP}-\delta\kappa^{2}_{P}\sim-4c_{0}xe^{-x}.
\end{equation}
Their relative normalization can therefore be tested through
\begin{equation}
R(x)\equiv\frac{\delta\kappa^{2,\mathrm{lat}}_{AP}-\delta\kappa^{2,\mathrm{lat}}_{P}}{x(\kappa_{P}-x)}\xrightarrow{x\to\infty}-4,\label{eq:screening-ratio}
\end{equation}
in the continuum limit. The same limit holds in the two-dimensional Ising model, as shown
in app.~\ref{sec:ising2d}. In
that case, it arises from the vacuum-energy difference between the
fermionic boundary sectors.

\section{Screening masses and the forward amplitude}\label{sec:candidate-massive-curvature}

We now compare the Monte Carlo screening masses in the massive disordered
phase with the large-circumference predictions of sec.~\ref{ssec:wrapping-predictions},
extracting information about the forward scattering amplitude.

\subsection{Screening masses}

\begin{figure}[t]
\centering \includegraphics[width=1\linewidth]{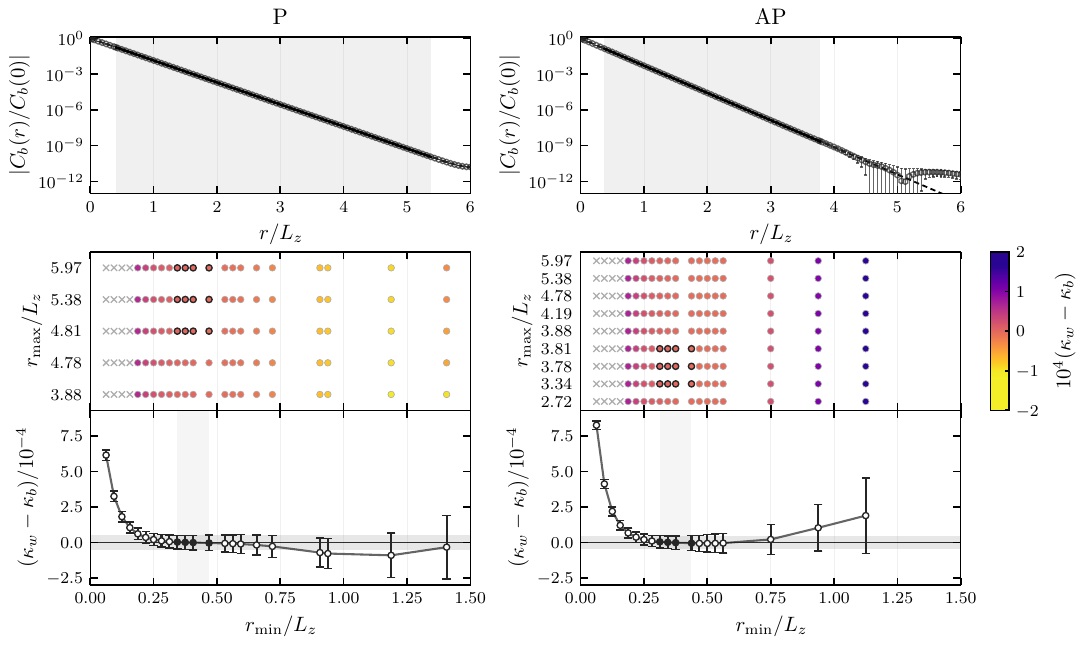}
\caption{Correlator-window selection for matched periodic (left) and anti-periodic
(right) ensembles at $\beta=0.218691168098$, $L=384$ and $L_{z}=32$.
Top: the measured correlators, normalized at $r=0$. Shading identifies
the fit interval shown. Middle: one marker per tested window. Rows
are spaced equally and labelled by $r_{\max}/L_{z}$, columns by $r_{\min}/L_{z}$.
Colour shows $10^{4}(\kappa_{w}-\kappa_{b})$, where $\kappa_{w}=L_{z}m_{w}$
is the mass fitted in window $w$ and $\kappa_{b}$ is the plateau
estimate. Grey crosses mark windows rejected because $\chi^{2}$ is
too large. Black outlines identify the selected windows. Bottom: dependence
on the lower endpoint at fixed upper endpoint, with selected windows
filled black.}
\label{fig:candidate-window-scan}
\end{figure}

We vary both endpoints of the correlator fit interval and retain ranges
over which the fitted mass is stable, as illustrated
in fig.~\ref{fig:candidate-window-scan}. The fitted masses are generally
more sensitive to the lower fit limit than to the upper one. We exclude
geometries and sectors for which no stable estimate can be obtained.
We use $q=12$. The decompactified mass $m$ is determined at the
same coupling from periodic cubic lattices using the same fitting
procedure. We account for the uncertainty in the decompactified mass
$m$ by recalculating $x=mL_{z}$ and the screening-mass shifts in
each jackknife sample. This also preserves the correlations between
the periodic and anti-periodic measurements, which share the same
estimate of $m$.

\begin{figure}[t]
\begin{centering}
\includegraphics[width=0.96\linewidth]{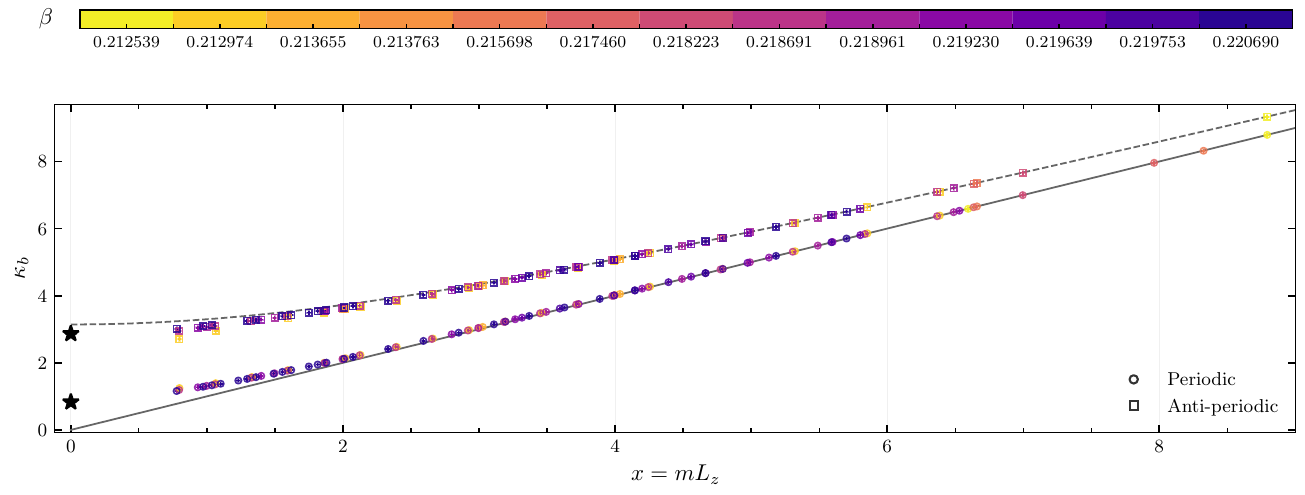}
\par\end{centering}
\begin{centering}
\includegraphics[width=0.96\linewidth]{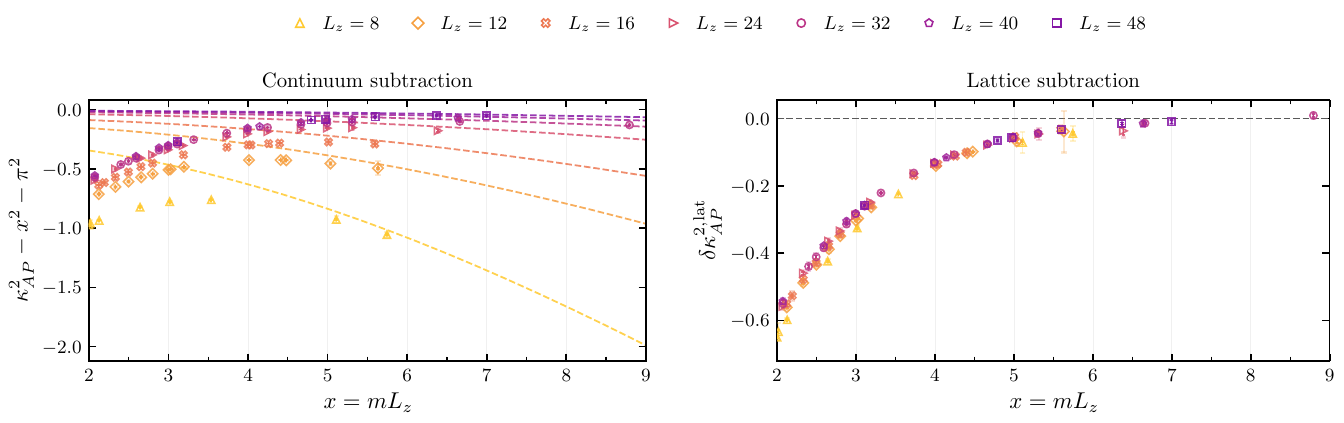}
\par\end{centering}
\caption{Top: Measured screening gaps $\kappa_{P}$ and $\kappa_{AP}$ at $q=12$,
shown at fixed couplings. Colours indicate $\beta$, and grey curves
show the continuum free-particle predictions $x$ and $\sqrt{x^{2}+\pi^{2}}$.
Stars at $x=0$ mark the critical slab-limit estimates from sec.~\ref{sec:critical-screening}.
Inner error bars are statistical, while outer bars include variations
across correlator fit windows. Bottom: Comparison of the continuum
and lattice-dispersion subtractions in the anti-periodic sector. Both
panels show the same measurements at $q=12$. The bottom-left panel
shows $\kappa^{2}_{AP}-x^{2}-\pi^{2}$, with coloured dashed curves
indicating the free-lattice contribution $(\kappa^{\mathrm{free,lat}}_{AP})^{2}-x^{2}-\pi^{2}$.
The bottom-right panel shows the lattice-corrected shifts $\delta\kappa^{2,\mathrm{lat}}_{AP}$
defined in eq. \eqref{eq:bp}.}
\label{fig:massive-kappa-beta}\label{fig:candidate-dispersion-subtraction}
\end{figure}

In the continuum, the free-particle screening gaps
are $\kappa^{\mathrm{free,cont}}_{b}=\sqrt{x^{2}+\theta^{2}_{b}}$.
At finite lattice spacing, the nearest-neighbour free-lattice dispersion
instead gives
\begin{equation}
\kappa^{\mathrm{free,lat}}_{b}=2L_{z}\,\operatorname{arsinh}\sqrt{\sinh^{2}\left(\frac{x}{2L_{z}}\right)+\sin^{2}\left(\frac{\theta_{b}}{2L_{z}}\right)}.
\end{equation}
The top panel of fig.~\ref{fig:massive-kappa-beta} compares the
measured screening masses with these free-particle predictions. The
bottom-left panel shows the anti-periodic squared-mass shift $\kappa^{2}_{AP}-x^{2}-\theta^{2}_{AP}$,
together with the corresponding free-lattice contribution $(\kappa^{\mathrm{free,lat}}_{AP})^{2}-x^{2}-\theta^{2}_{AP}$
(dashed curves).

For the subsequent analysis, we instead perform the subtraction in
the variable entering the lattice dispersion relation. Since the lattice
inverse propagator depends on $4\sin^{2}(p_{\mu}/2)$, the screening
pole at imaginary momentum involves $4\sinh^{2}\left(\kappa/(2L_{z})\right)$.
We therefore define
\begin{equation}
\delta\kappa^{2,\mathrm{lat}}_{b}=4L^{2}_{z}\left[\sinh^{2}\left(\frac{\kappa_{b}}{2L_{z}}\right)-\sinh^{2}\left(\frac{\kappa^{\mathrm{free,lat}}_{b}}{2L_{z}}\right)\right],\label{eq:bp}
\end{equation}
which approaches $\delta\kappa^{2}_{b}$ in the continuum limit. This
subtraction removes the free-particle kinematic lattice contribution
but does not eliminate interaction-dependent discretization effects,
whose impact we assess by varying the minimum $L_{z}$ included in
the fits. The resulting shifts are shown in the bottom-right panel
of fig.~\ref{fig:massive-kappa-beta}, where a small residual offset
persists for $L_{z}=8$.

\begin{figure}[t]
\centering \includegraphics[width=1\linewidth]{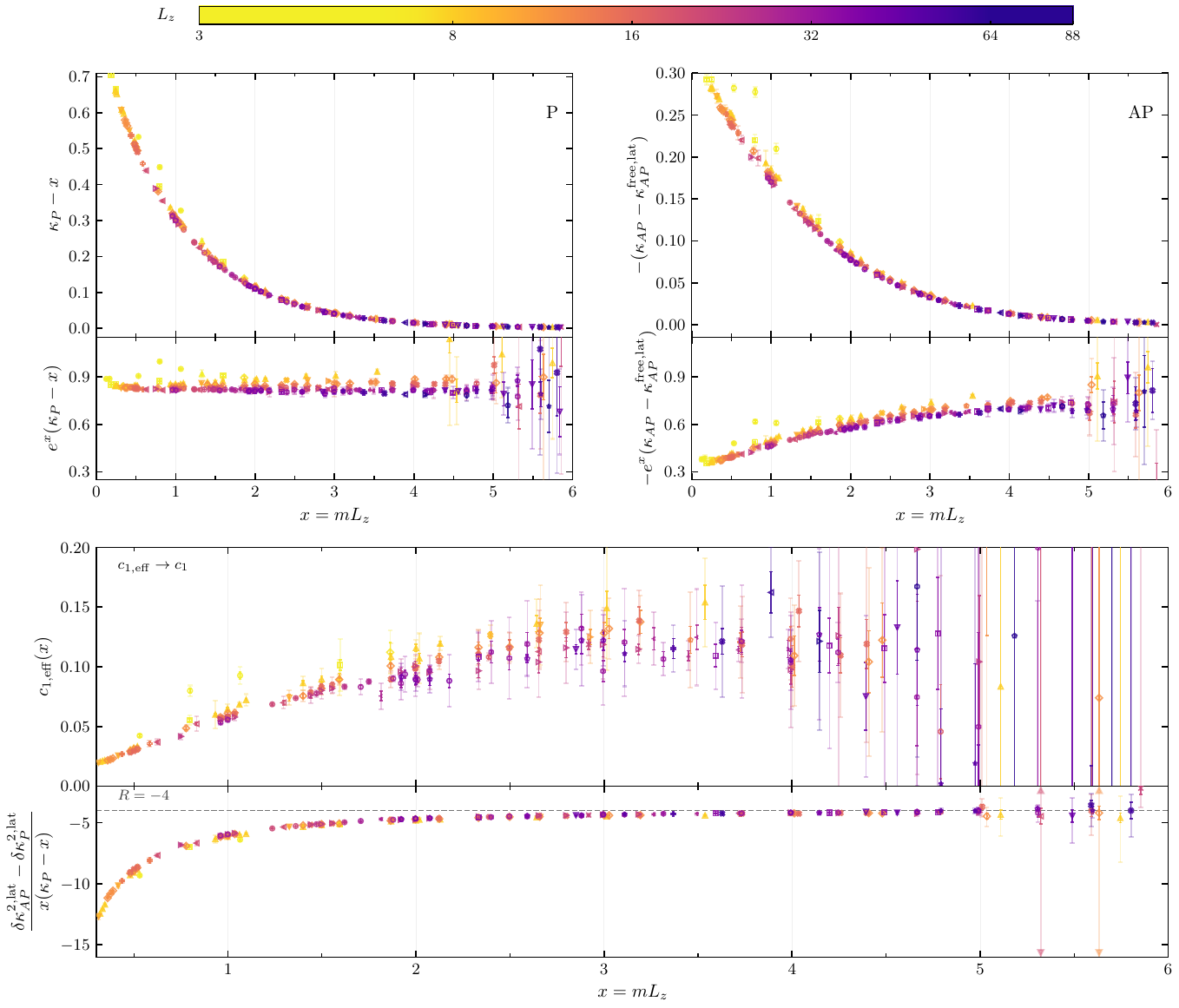}
\caption{Measured screening-mass shifts in the periodic and anti-periodic sectors
for $q=12$. Top row: shifts relative to the free-lattice reference.
Second row: the same shifts multiplied by $e^{x}$, which approach
constants at large $x$. The bottom two panels show $c_{1,\mathrm{eff}}(x)$
and $R$. Inner error bars are statistical and outer bars include
variation across fit windows.{} The
horizontal error bars, due to the uncertainty in $m$, are represented
but are generally smaller than the markers. Arrowheads mark outer
ratio errors extending beyond the panel.}
\label{fig:candidate-main-shifts}
\end{figure}

Figure~\ref{fig:candidate-main-shifts} shows the lattice-subtracted
screening-mass shifts and their exponential rescaling. At fixed $x=mL_{z}$,
increasing $L_{z}$ reduces the lattice mass $m=x/L_{z}$, so the
dependence on $L_{z}$ probes the approach to the continuum limit.
The periodic shift is positive and the anti-periodic shift negative,
consistent with the opposite leading winding contributions predicted
in sec.~\ref{ssec:wrapping-predictions}. The rescaled periodic shift
exhibits only weak dependence on $x$ for $x\gtrsim1$, whereas the
anti-periodic shift approaches its leading asymptotic behavior around
$x\sim\pi$. This slower approach may reflect the displacement of
the anti-periodic winding saddles to $\nu=\pm i\pi m/x$, compared
with $\nu=0$ in the periodic sector. The ratio $R(x)$, defined in
eq.~\eqref{eq:screening-ratio}, approaches its predicted asymptotic
value of $-4$ around $x\simeq3$, consistent with the leading winding
contribution becoming dominant in both sectors.

\subsection{Scattering amplitudes}

We first extract $c_{1}$ by combining the periodic and anti-periodic
shifts, where it is the leading asymptotic contribution. A joint fit
of the scaled shifts then determines $c_{0}$.

\subsubsection{Second derivative of the forward amplitude }

The relation $c_{2,AP}-c_{2,P}=\pi^{2}c_{1}$ allows us to isolate
the second derivative of the forward amplitude. We define
\begin{equation}
c_{1,\mathrm{eff}}(x)=-\frac{xe^{x}}{2\pi^{2}}\left(\delta\kappa^{2,\mathrm{lat}}_{P}+\delta\kappa^{2,\mathrm{lat}}_{AP}\right)\xrightarrow{x\to\infty}c_{1},
\end{equation}
where the leading contributions cancel according to eq.~\eqref{eq:shortest-winding-expansion}. The asymptotic limit is understood after taking the continuum limit at fixed $x$. Related cancellations of leading finite-volume corrections through combinations of periodic and anti-periodic boundary conditions have been exploited in lattice QCD \cite{Briceno2014Twisted}.
For the shortest winding, the first subleading correction gives
\begin{equation}
\left.c_{1,\mathrm{eff}}(x)\right|_{|n|=1}=c_{1}+\frac{c_{1}+2c_{2,P}}{x}+O(x^{-2}).\label{eq:candidate-difference-fit}
\end{equation}
The first full-width panel of fig.~\ref{fig:candidate-main-shifts}
shows this combination. A constant fit over $3\leq x\leq5$, with
$q=12$ and $L_{z}>16$, gives $0.1132(17)$, with $\chi^{2}/\mathrm{dof}=40.64/36$.

To assess the sensitivity to subleading corrections, we also include
the $1/x$ term and vary $x_{\min}\in\left[2,3\right]$ in steps of
$0.25$, imposing $L_{z}>16,24,32$. The retained estimates, listed
in tab.~\ref{tab:candidate-difference-fits}, span $0.106-0.136$,
excluding $x_{\text{min}}=2$ because of its poor fit quality. Taking
their midpoint and assigning half the spread as a conservative systematic
uncertainty gives the shortest-winding estimate
\begin{equation}
c_{1}=0.121(15)_{\mathrm{sys}}.\label{eq:difference}
\end{equation}

\begin{table}[t]
\setlength{\tabcolsep}{2.5pt}
\begin{centering}
{\footnotesize{}%
\begin{tabular}{c|ccc|ccc|ccc}
\hline 
 & \multicolumn{3}{c|}{{\footnotesize$L_{z}>16$}} & \multicolumn{3}{c|}{{\footnotesize$L_{z}>24$}} & \multicolumn{3}{c}{{\footnotesize$L_{z}>32$}}\tabularnewline
\hline 
{\footnotesize$x_{\min}$} & {\footnotesize$c_{1}$} & {\footnotesize$c_{2,P}$} & {\footnotesize$\chi^{2}/\mathrm{dof}$} & {\footnotesize$c_{1}$} & {\footnotesize$c_{2,P}$} & {\footnotesize$\chi^{2}/\mathrm{dof}$} & {\footnotesize$c_{1}$} & {\footnotesize$c_{2,P}$} & {\footnotesize$\chi^{2}/\mathrm{dof}$}\tabularnewline
\hline 
{\footnotesize$2.00$} & {\footnotesize$0.148(4)$} & {\footnotesize$-0.127(6)$} & {\footnotesize$100.80/57$} & {\footnotesize$0.142(4)$} & {\footnotesize$-0.119(7)$} & {\footnotesize$62.06/42$} & {\footnotesize$0.150(10)$} & {\footnotesize$-0.130(18)$} & {\footnotesize$34.54/23$}\tabularnewline
{\footnotesize$2.25$} & {\footnotesize$0.127(5)$} & {\footnotesize$-0.086(10)$} & {\footnotesize$61.24/52$} & {\footnotesize$0.125(7)$} & {\footnotesize$-0.082(14)$} & {\footnotesize$42.63/38$} & {\footnotesize$0.131(12)$} & {\footnotesize$-0.09(2)$} & {\footnotesize$26.01/21$}\tabularnewline
{\footnotesize$2.50$} & {\footnotesize$0.120(8)$} & {\footnotesize$-0.072(16)$} & {\footnotesize$56.40/47$} & {\footnotesize$0.125(9)$} & {\footnotesize$-0.082(19)$} & {\footnotesize$42.39/35$} & {\footnotesize$0.136(16)$} & {\footnotesize$-0.10(3)$} & {\footnotesize$25.81/20$}\tabularnewline
{\footnotesize$2.75$} & {\footnotesize$0.106(11)$} & {\footnotesize$-0.04(2)$} & {\footnotesize$49.70/43$} & {\footnotesize$0.113(13)$} & {\footnotesize$-0.06(3)$} & {\footnotesize$39.05/33$} & {\footnotesize$0.12(2)$} & {\footnotesize$-0.06(4)$} & {\footnotesize$23.99/19$}\tabularnewline
{\footnotesize$3.00$} & {\footnotesize$0.113(18)$} & {\footnotesize$-0.06(4)$} & {\footnotesize$40.64/35$} & {\footnotesize$0.12(2)$} & {\footnotesize$-0.07(5)$} & {\footnotesize$31.07/28$} & {\footnotesize$0.13(3)$} & {\footnotesize$-0.10(7)$} & {\footnotesize$21.88/16$}\tabularnewline
\hline 
\end{tabular}}{\footnotesize\par}
\par\end{centering}
\caption{Fits of the screening-shift difference to eq. \eqref{eq:candidate-difference-fit}
for three lower lattice cuts. The row with $x_{\min}=2$ is excluded
from the systematic estimate.}\label{tab:candidate-difference-fits}
\end{table}

\subsubsection{Forward amplitude }\label{sec:candidate-amplitude-fits}

To extract the amplitude itself, we now fit both sectors jointly,
imposing the relations between their asymptotic coefficients derived
in sec.~\ref{ssec:wrapping-predictions}. Retaining the shortest
winding through order $x^{-2}$ gives the three-parameter fit
\begin{equation}
\begin{aligned}\frac{e^{x}}{2x}\delta\kappa^{2,\mathrm{lat}}_{P} & =c_{0}+\frac{c_{1}}{x}+\frac{c_{2,P}}{x^{2}},\\
-\frac{e^{x}}{2x}\delta\kappa^{2,\mathrm{lat}}_{AP} & =c_{0}+\frac{c_{1}}{x}+\frac{c_{2,P}+\pi^{2}c_{1}}{x^{2}}.
\end{aligned}
\end{equation}
The fits use $x\leq6$, with uncertainties that include correlator
fit-window variations. For each $L_{z}>16,24,32$ cut, we vary $x_{\min}$
in steps of 0.25 and retain the six fits with $2.5\leq x_{\min}\leq3.75$.
Since these fits share data, we average their central values and use
the geometric mean of their fit errors as a representative uncertainty,
without treating them as independent measurements. The systematic
uncertainty is half the spread across the retained fits. The different
$L_{z}$ cuts are reported separately to assess residual discretization
effects.

The results are listed in tab.~\ref{tab:candidate-joint-fits}. The
coefficients agree across the three lattice cuts, and the extracted
$c_{1}$ is consistent with the shortest-winding estimate in eq.~\eqref{eq:difference}.

\begin{table}[t]
\begin{centering}
\begin{tabular}{ccccc}
\hline 
$L_{z}\text{ cut}$ & $c_{0}$ & $c_{1}$ & $c_{2,P}$ & $c_{2,AP}\text{ (inferred)}$\tabularnewline
\hline 
$L_{z}>16$ & $0.798(7)(11)$ & $0.114(5)(2)$ & $-0.11(10)(18)$ & $1.02(10)(20)$\tabularnewline
$L_{z}>24$ & $0.793(8)(16)$ & $0.115(5)(3)$ & $-0.07(12)(22)$ & $1.07(12)(24)$\tabularnewline
$L_{z}>32$ & $0.790(12)(6)$ & $0.111(10)(6)$ & $-0.11(17)(9)$ & $0.99(17)(11)$\tabularnewline
\hline 
\end{tabular}
\par\end{centering}
\captionsetup{type=table}\caption{Joint quadratic-fit averages for $2.5\protect\leq x_{\min}\protect\leq3.75$.
The first and second parentheses give the fit and systematic uncertainties.
The last column is derived from $c_{2,AP}=c_{2,P}+\pi^{2}c_{1}$.}\label{tab:candidate-joint-fits}
\end{table}

\subsubsection{Higher-winding corrections}\label{sec:winding-corrections}

We assess the sensitivity to higher windings by comparing the leading
single-particle winding contribution with the sum of the first two,
using measurements with $x\leq5$ and $L_{z}>16,24,32$. Higher single-particle windings do not exhaust the subleading finite-volume corrections, which also receive multiparticle
contributions \cite{Colangelo:2006mp}. We therefore use the
two-winding approximation as a stability check rather than
a complete estimate of the truncation uncertainty.

Keeping the $1/x$ correction in $c_{1,\mathrm{eff}}(x)$ requires
the rescaled sector shifts through $x^{-3}$. We use this order in
both fits. For $N=1,2$, the contribution is
\begin{align}
\left.\delta\kappa^{2,\mathrm{lat}}_{b}\right|_{|n|=N}\simeq & \frac{2x}{N}\eta^{N}_{b}e^{-Nx}\Bigg[c_{0}+\frac{c_{1}}{Nx}+\frac{c_{2,P}}{N^{2}x^{2}}+\frac{c_{3,P}}{N^{3}x^{3}}\nonumber \\
 & +\delta_{b,AP}\frac{\pi^{2}}{x^{2}}\left(c_{1}+\frac{c_{1}+2c_{2,P}}{Nx}\right)\Bigg].\label{eq:second-winding-shift}
\end{align}
The additional coefficient $c_{3,P}$ is common to the shortest-winding
terms of both sectors and cancels from their difference. 

In the difference fit, $c_{0}$ is taken from the joint fit with the
same winding terms and data cuts. Including the suppressed term proportional
to $c_{3,P}$ changes $c_{1}$ by less than $0.001$.

\begin{figure}[t]
\centering \includegraphics[width=1\linewidth]{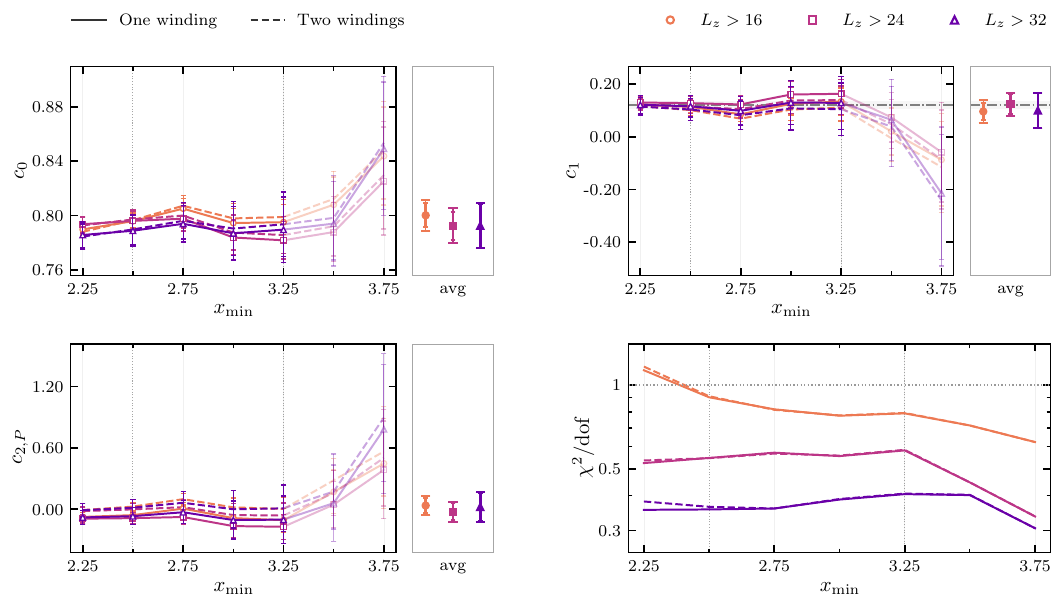}
\caption{Stability of the joint fits through $x^{-3}$ with $L_{z}>16,24,32$
and $x_{\max}=5$. Solid and dashed curves show one and two windings,
respectively. Colours distinguish the three lattice cuts. Vertical
dotted lines delimit the cuts retained for the averages. The higher
cuts shown faintly are excluded. The detached $\mathrm{avg}$ panels
show the two-winding estimates in table~\ref{tab:winding-summary},
with thick bars for the fit uncertainty and thin bars for the fit
and systematic uncertainties added in quadrature. The grey line and
band in the $c_{1}$ panel and its average panel show the shortest-winding
difference estimate in eq.~\eqref{eq:difference}. The bottom-right
panel shows $\chi^{2}/\mathrm{dof}$.}
\label{fig:candidate-winding-stability}
\end{figure}

Figure~\ref{fig:candidate-winding-stability} compares the coefficients
and goodness of fit for the two winding approximations. For each $L_{z}$
cut, we average the four two-winding estimates with $x_{\min}=2.5,2.75,3,3.25$.
The geometric mean of their fit errors gives the representative fit
uncertainty, while the largest deviation from the average gives the
systematic uncertainty. Tab. ~\ref{tab:winding-summary} summarizes
the results.

\begin{table}[t]
\begin{centering}
\begin{tabular}{ccccc}
\hline 
$L_{z}\text{ cut}$ & $c_{0}$ & $c_{1}\text{ (joint)}$ & $c_{2,P}$ & $c_{1}\text{ (difference)}$\tabularnewline
\hline 
$L_{z}>16$ & $0.800(9)(7)$ & $0.096(33)(27)$ & $0.04(7)(6)$ & $0.098(35)(10)$\tabularnewline
$L_{z}>24$ & $0.792(10)(7)$ & $0.124(39)(19)$ & $-0.02(9)(4)$ & $0.103(42)(8)$\tabularnewline
$L_{z}>32$ & $0.792(16)(4)$ & $0.100(65)(18)$ & $0.02(14)(4)$ & $0.114(69)(11)$\tabularnewline
\hline 
\end{tabular}
\par\end{centering}
\caption{Joint and difference estimates from the two-winding fits over $x_{\min}=2.5,2.75,3,3.25$,
with $x_{\max}=5$. The first and second parentheses give the fit
and systematic uncertainties. The coefficients $c_{0}$ and $c_{2,P}$
come from the joint fits.}\label{tab:winding-summary}
\end{table}

\subsection{S-matrix bootstrap comparison }\label{sec:candidate-forward-systematics}

To compare with the S-matrix bootstrap bounds of~\cite{Chen:2022nym},
we use the dimensionless observables
\begin{equation}
\Lambda_{0,0}=\frac{\mathcal{M}(2m^{2},0,2m^{2})}{m},\qquad\Lambda_{2,0}=\frac{m^{3}}{2}\left.\frac{\partial^{2}\mathcal{M}(s,t)}{\partial s^{2}}\right|_{s=2m^{2},t=0}.
\end{equation}
These are related to the large-circumference coefficients by $\Lambda_{0,0}=-8\pi c_{0}$
and $\Lambda_{2,0}=2\pi c_{1}$. Using the joint estimate with $L_{z}>16$
from section~\ref{sec:winding-corrections}, we obtain
\begin{equation}
\Lambda_{0,0}=-20.11(22)_{\mathrm{fit}}(18)_{\mathrm{sys}},\qquad\Lambda_{2,0}=0.60(21)_{\mathrm{fit}}(17)_{\mathrm{sys}}.
\end{equation}

\begin{figure}[t]
\centering{}\includegraphics[width=0.85\linewidth]{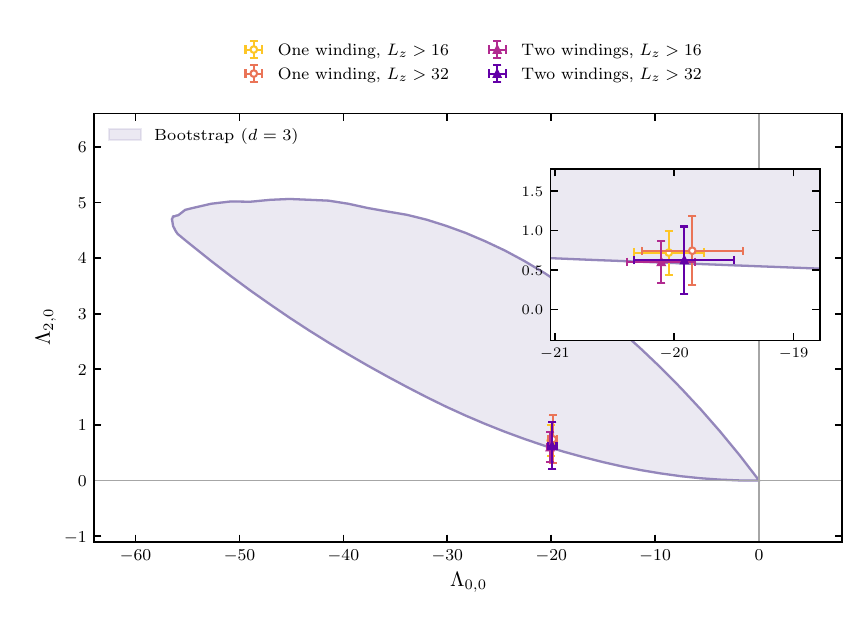}\caption{Comparison with the three-dimensional bootstrap bounds of \cite{Chen:2022nym},
using the numerical data of \cite{ChenFitzpatrickKarateev2022Data}.
The shaded domain is the $d=3$ forward-limit region of their figure
8. Circles and triangles show the one- and two-winding joint estimates,
respectively, at the same expansion order. The main results use $L_{z}>16$,
and we also show $L_{z}>32$. All estimates use $x_{\min}=2.5,2.75,3,3.25$
and $x_{\max}=5$. Error bars combine the fit and systematic uncertainties
in quadrature.}\label{fig:candidate-bootstrap}
\end{figure}

Figure~\ref{fig:candidate-bootstrap} compares the one- and two-winding
estimates with the three-dimensional bootstrap bounds of~\cite{Chen:2022nym}.{}
The four labelled points show both winding approximations at $L_{z}>16$
and $L_{z}>32$. The estimates remain compatible under these changes
of lattice cut and winding approximation. The bootstrap analysis assumes
the absence of bound-state poles in the elastic scattering amplitude.
This condition is satisfied in the massive disordered Ising theory,
where the correlation bounds \cite{OttVelenik2019,Lebowitz1974GHS}
and reflection positivity exclude $\mathbb{Z}_{2}$-even states below
the two-particle threshold, as discussed in app.~\ref{app:bound_state}.
At the central value of $\Lambda_{0,0}$, the lower boundary is approximately
$\Lambda_{2,0}=0.595$\,\footnote{From the numerical data \cite{ChenFitzpatrickKarateev2022Data},
using the extrapolation specified in section 5.1 of \cite{Chen:2022nym}
and linear interpolation in $\Lambda_{0,0}$.}, or $c_{1}=0.095$. Our central estimate lies close to the lower boundary of the numerically estimated allowed region, and its uncertainty overlaps this boundary. The precision does not establish saturation of the bound.

The coefficient $c_{2,P}$ also determines the fourth derivative of
the forward amplitude through
\begin{equation}
\Lambda_{4,0}=\frac{\pi}{6}(c_{1}-c_{2,P}).
\end{equation}
The forward-limit positivity bounds $\Lambda_{2,0}\geq0$ and $0\leq\Lambda_{4,0}\leq\Lambda_{2,0}/4$
\cite{Chen:2022nym} translate into
\begin{equation}
c_{1}\geq0,\qquad-2c_{1}\leq c_{2,P}\leq c_{1}.
\end{equation}
The central fitted coefficients satisfy these constraints. We obtain
$\Lambda_{4,0}=0.03(5)_{\mathrm{fit}}(5)_{\mathrm{sys}}$, although
the uncertainty is too large for a stringent test of the bounds.

\section{Discussion}

We have determined the lowest spin-coupled screening masses of the
three-dimensional Ising theory on $\mathbb{R}^{2}\times S^{1}\text{}$,
with periodic and $\mathbb{Z}_{2}$-twisted boundary conditions. At
criticality, we obtain universal screening gaps and find that the
twisted gap lies below the free-dispersion reference inferred from
the periodic sector. In the massive disordered phase, Lüscher's relation
connects the finite-circle corrections to the decompactified forward
scattering amplitude. In the shortest-winding approximation, adding
the periodic and anti-periodic squared-mass shifts cancels the leading
contributions, allowing us to isolate the second derivative of the
forward amplitude. Combining both boundary conditions, we obtain $\Lambda_{0,0}=-20.11(22)_{\mathrm{fit}}(18)_{\mathrm{sys}}$
and $\Lambda_{2,0}=0.60(21)_{\mathrm{fit}}(17)_{\mathrm{sys}}$. These
estimates are compatible with the three-dimensional S-matrix bootstrap
bounds{} \cite{Chen:2022nym}.
The central point lies close to the lower boundary of the allowed
region, although the present uncertainties do not establish saturation.
We have tested the stability of the extracted coefficients under changes
of the fitting range, lattice cutoff, and inclusion of the second
single-particle winding.

Our periodic critical gap agrees with the recent thermal-bootstrap and Monte Carlo determinations~\cite{BarratScreeningMassInPrep}, extending previous comparisons between thermal-bootstrap predictions and Monte Carlo data to the asymptotic spatial decay of the spin correlator~\cite{Iliesiu:2018fao,Iliesiu:2018zlz,Barrat:2025nvu,Barrat:2025wbi}. The anti-periodic gap provides a corresponding benchmark for extensions to $\mathbb{Z}_2$-twisted sectors. Despite the symmetry-weighted
thermal trace, the anti-periodic spin correlator admits a spectral
representation with nonnegative weights when quantized along an extended
direction. Whether this positivity can provide additional thermal-bootstrap
constraints remains to be investigated.

Beyond the subthreshold coefficients extracted here, comparing screening-mass
shifts with the unexpanded winding integrals of bootstrap-allowed
amplitudes could constrain the momentum dependence of the forward
amplitude. Varying the circumference and compact momentum would probe
different regions of the analytically continued amplitude, provided
higher-winding and multiparticle corrections are controlled.

\paragraph*{AI disclosure}

I used ChatGPT Sol 6.2 and Astra 6.2 (OpenAI) to assist in code writing,
data analysis, plot generation and some mild text editing. The author 
takes full responsibility for the validity of the results and for their
scientific interpretation.

\paragraph*{Acknowledgments }

I was supported by FCT - Fundação para a Ciência e Tecnologia, I.P.,
through doctoral grant 2021.04743.BD \url{https://doi.org/10.54499/2021.04743.BD}.
I acknowledge computing time provided by GRID FEUP. I also thank
the Centro de Física do Porto, funded by the Portuguese Foundation
for Science and Technology (FCT) through Strategic Funding UIDB/04650/2020.

\bibliographystyle{JHEP}
\bibliography{bib}

@article{Chubukov:1993aau,
    author = "Chubukov, Andrey V. and Sachdev, Subir and Ye, Jinwu",
    title = "{Theory of two-dimensional quantum Heisenberg antiferromagnets with a nearly critical ground state}",
    eprint = "cond-mat/9304046",
    archivePrefix = "arXiv",
    doi = "10.1103/PhysRevB.49.11919",
    journal = "Phys. Rev. B",
    volume = "49",
    pages = "11919--11961",
    year = "1994"
}

@article{Sachdev:2009fs,
    author = "Sachdev, Subir",
    title = "{Finite temperature dissipation and transport near quantum critical points}",
    booktitle = "{Understanding Quantum Phase Transitions}",    
    eprint = "0910.1139",
    archivePrefix = "arXiv",
    primaryClass = "cond-mat.str-el",
    doi = "10.1201/b10273-3",
    month = "10",
    year = "2009"
}

@article{Laine:2003bd,
    author = "Laine, M. and Vepsalainen, M.",
    title = "{Mesonic correlation lengths in high temperature QCD}",
    eprint = "hep-ph/0311268",
    archivePrefix = "arXiv",
    reportNumber = "BI-TP-2003-31, HIP-2003-58-TH",
    doi = "10.1088/1126-6708/2004/02/004",
    journal = "JHEP",
    volume = "02",
    pages = "004",
    year = "2004"
}

@article{DallaBrida:2021ddx,
    author = "Dalla Brida, Mattia and Giusti, Leonardo and Harris, Tim and Laudicina, Davide and Pepe, Michele",
    title = "{Non-perturbative thermal QCD at all temperatures: the case of mesonic screening masses}",
    eprint = "2112.05427",
    archivePrefix = "arXiv",
    primaryClass = "hep-lat",
    reportNumber = "CERN-TH-2021-211",
    doi = "10.1007/JHEP04(2022)034",
    journal = "JHEP",
    volume = "04",
    pages = "034",
    year = "2022"
}

@article{Giusti:2024ohu,
    author = "Giusti, Leonardo and Harris, Tim and Laudicina, Davide and Pepe, Michele and Rescigno, Pietro",
    title = "{Baryonic screening masses in QCD at high temperature}",
    eprint = "2405.04182",
    archivePrefix = "arXiv",
    primaryClass = "hep-lat",
    doi = "10.1016/j.physletb.2024.138799",
    journal = "Phys. Lett. B",
    volume = "855",
    pages = "138799",
    year = "2024"
}

@article{Matos:2026kgi,
    author = "Matos, Jos{\'e}",
    title = "{Monte Carlo reconstruction of symmetry-twisted partition function ratios: the critical 3D Ising}",
    eprint = "2607.00106",
    archivePrefix = "arXiv",
    primaryClass = "hep-lat",
    month = "6",
    year = "2026"
}

@article{Henkel:1985gk,
    author = "Henkel, Malte",
    title = "{Universal Ratios of Scaling Amplitudes in the Hamiltonian Limit of the Three-dimensional Ising Model}",
    reportNumber = "BONN-HE-85-35",
    doi = "10.1088/0305-4470/19/5/006",
    journal = "J. Phys. A",
    volume = "19",
    pages = "L247",
    year = "1986"
}

@article{Weston:1990gt,
    author = "Weston, R. A.",
    title = "{Finite Size Scaling of the Three-dimensional Ising Model}",
    reportNumber = "DTP-90/05",
    doi = "10.1016/0370-2693(90)90303-N",
    journal = "Phys. Lett. B",
    volume = "248",
    pages = "340--346",
    year = "1990"
}

@article{Weigel:1999ns,
    author = "Weigel, Martin and Janke, Wolfhard",
    title = "{Universal amplitudes in the finite size scaling of the three-dimensional spin models}",
    eprint = "cond-mat/9809253",
    archivePrefix = "arXiv",
    reportNumber = "NTZ-5-1999",
    doi = "10.1103/PhysRevLett.82.2318",
    journal = "Phys. Rev. Lett.",
    volume = "82",
    pages = "2318--2321",
    year = "1999"
}

@article{Weigel:2000ey,
    author = "Weigel, Martin and Janke, Wolfhard",
    title = "{Monte Carlo study of the scaling of universal correlation lengths in three-dimensional O(n) spin models}",
    eprint = "cond-mat/0003124",
    archivePrefix = "arXiv",
    reportNumber = "LU-ITP-2000-001",
    doi = "10.1103/PhysRevB.62.6343",
    journal = "Phys. Rev. B",
    volume = "62",
    pages = "6343--6359",
    year = "2000"
}

@article{Cardy:1984epx,
    author = "Cardy, J. L.",
    title = "{Conformal invariance and universality in finite-size scaling}",
    doi = "10.1088/0305-4470/17/7/003",
    journal = "J. Phys. A",
    volume = "17",
    number = "7",
    pages = "L385",
    year = "1984"
}

@article{Sachdev:1996ed,
    author = "Sachdev, S.",
    title = "{Theory of finite temperature crossovers near quantum critical points close to, or above, their upper critical dimension}",
    eprint = "cond-mat/9606083",
    archivePrefix = "arXiv",
    doi = "10.1103/PhysRevB.55.142",
    journal = "Phys. Rev. B",
    volume = "55",
    pages = "142",
    year = "1997"
}

@article{Iliesiu:2018fao,
    author = "Iliesiu, Luca and Kolo{\u{g}}lu, Murat and Mahajan, Raghu and Perlmutter, Eric and Simmons-Duffin, David",
    title = "{The Conformal Bootstrap at Finite Temperature}",
    eprint = "1802.10266",
    archivePrefix = "arXiv",
    primaryClass = "hep-th",
    reportNumber = "CALT-TH-2018-013, PUPT-2550",
    doi = "10.1007/JHEP10(2018)070",
    journal = "JHEP",
    volume = "10",
    pages = "070",
    year = "2018"
}

@article{Iliesiu:2018zlz,
    author = "Iliesiu, Luca and Kolo{\u{g}}lu, Murat and Simmons-Duffin, David",
    title = "{Bootstrapping the 3d Ising model at finite temperature}",
    eprint = "1811.05451",
    archivePrefix = "arXiv",
    primaryClass = "hep-th",
    reportNumber = "CALT-TH-2018-049, PUPT-2573",
    doi = "10.1007/JHEP12(2019)072",
    journal = "JHEP",
    volume = "12",
    pages = "072",
    year = "2019"
}

@article{Barrat:2025nvu,
    author = "Barrat, Julien and Bozkurt, Deniz N. and Marchetto, Enrico and Miscioscia, Alessio and Pomoni, Elli",
    title = "{The analytic bootstrap at finite temperature}",
    eprint = "2506.06422",
    archivePrefix = "arXiv",
    primaryClass = "hep-th",
    reportNumber = "DESY-25-078",
    doi = "10.1007/JHEP05(2026)104",
    journal = "JHEP",
    volume = "05",
    pages = "104",
    year = "2026"
}

@article{Barrat:2025wbi,
    author = "Barrat, Julien and Marchetto, Enrico and Miscioscia, Alessio and Pomoni, Elli",
    title = "{Thermal Bootstrap for the Critical O(N) Model}",
    eprint = "2411.00978",
    archivePrefix = "arXiv",
    primaryClass = "hep-th",
    reportNumber = "DESY-24-167",
    doi = "10.1103/PhysRevLett.134.211604",
    journal = "Phys. Rev. Lett.",
    volume = "134",
    number = "21",
    pages = "211604",
    year = "2025"
}

@article{Guo:2026xyl,
    author = "Guo, Yongwei and Li, Zhijin and Shen, Tinghong",
    title = "{Thermal Polyakov bootstrap}",
    eprint = "2609.28627",
    archivePrefix = "arXiv",
    primaryClass = "hep-th",
    month = "9",
    year = "2026"
}

@article{Barrat:2026jfg,
    author = "Barrat, Julien and Bozkurt, Deniz N. and Marchetto, Enrico and Miscioscia, Alessio and Pomoni, Elli",
    title = "{Analytic thermal bootstrap in momentum space: From thermal OPE to QNMs}",
    eprint = "2607.24919",
    archivePrefix = "arXiv",
    primaryClass = "hep-th",
    reportNumber = "DESY-26-094, YITP-SB-2026-13",
    month = "7",
    year = "2026"
}

@article{Luscher:1985dn,
    author = "Luscher, M.",
    title = "{Volume Dependence of the Energy Spectrum in Massive Quantum Field Theories. 1. Stable Particle States}",
    reportNumber = "DESY-85-144",
    doi = "10.1007/BF01211589",
    journal = "Commun. Math. Phys.",
    volume = "104",
    pages = "177",
    year = "1986"
}

@article{Klassen:1990ub,
    author = "Klassen, Timothy R. and Melzer, Ezer",
    title = "{On the relation between scattering amplitudes and finite size mass corrections in QFT}",
    reportNumber = "EFI-90-79, UMTG-160",
    doi = "10.1016/0550-3213(91)90566-G",
    journal = "Nucl. Phys. B",
    volume = "362",
    pages = "329--388",
    year = "1991"
}

@article{Chen:2022nym,
    author = "Chen, Hongbin and Fitzpatrick, A. Liam and Karateev, Denis",
    title = "{Nonperturbative bounds on scattering of massive scalar particles in d {\ensuremath{\geq}} 2}",
    eprint = "2207.12448",
    archivePrefix = "arXiv",
    primaryClass = "hep-th",
    doi = "10.1007/JHEP12(2022)092",
    journal = "JHEP",
    volume = "12",
    pages = "092",
    year = "2022"
}

@article{Ferrenberg:2018zst,
    author = "Ferrenberg, Alan M. and Xu, Jiahao and Landau, David P.",
    title = "{Pushing the limits of Monte Carlo simulations for the three-dimensional Ising model}",
    eprint = "1806.03558",
    archivePrefix = "arXiv",
    primaryClass = "physics.comp-ph",
    doi = "10.1103/PhysRevE.97.043301",
    journal = "Phys. Rev. E",
    volume = "97",
    number = "4",
    pages = "043301",
    year = "2018"
}

@article{Prokofev:2001ddj,
    author = "Prokof'ev, Nikolay and Svistunov, Boris",
    title = "{Worm Algorithms for Classical Statistical Models}",
    eprint = "cond-mat/0103146",
    archivePrefix = "arXiv",
    doi = "10.1103/PhysRevLett.87.160601",
    journal = "Phys. Rev. Lett.",
    volume = "87",
    pages = "160601",
    year = "2001"
}

@article{Wolff:2008km,
    author = "Wolff, Ulli",
    title = "{Simulating the All-Order Strong Coupling Expansion I: Ising Model Demo}",
    eprint = "0808.3934",
    archivePrefix = "arXiv",
    primaryClass = "hep-lat",
    reportNumber = "HU-EP-08-34",
    doi = "10.1016/j.nuclphysb.2008.09.033",
    journal = "Nucl. Phys. B",
    volume = "810",
    pages = "491--502",
    year = "2009"
}

@article{Hasenbusch:2025eno,
    author = "Hasenbusch, Martin",
    title = "{Precision estimates of large charge RG exponents $Y_q$ in the 3D XY universality class}",
    eprint = "2511.18321",
    archivePrefix = "arXiv",
    primaryClass = "hep-lat",
    doi = "10.1103/bnlx-8q4q",
    journal = "Phys. Rev. D",
    volume = "113",
    number = "1",
    pages = "014507",
    year = "2026"
}

@article{Wolff:1988uh,
    author = "Wolff, Ulli",
    title = "{Collective Monte Carlo Updating for Spin Systems}",
    reportNumber = "DESY-88-144",
    doi = "10.1103/PhysRevLett.62.361",
    journal = "Phys. Rev. Lett.",
    volume = "62",
    pages = "361",
    year = "1989"
}

@article{Chang:2024whx,
    author = "Chang, Cyuan-Han and Dommes, Vasiliy and Erramilli, Rajeev S. and Homrich, Alexandre and Kravchuk, Petr and Liu, Aike and Mitchell, Matthew S. and Poland, David and Simmons-Duffin, David",
    title = "{Bootstrapping the 3d Ising stress tensor}",
    eprint = "2411.15300",
    archivePrefix = "arXiv",
    primaryClass = "hep-th",
    reportNumber = "CALT-TH 2024-047",
    doi = "10.1007/JHEP03(2025)136",
    journal = "JHEP",
    volume = "03",
    pages = "136",
    year = "2025"
}

@article{Reehorst:2021hmp,
    author = "Reehorst, Marten",
    title = "{Rigorous bounds on irrelevant operators in the 3d Ising model CFT}",
    eprint = "2111.12093",
    archivePrefix = "arXiv",
    primaryClass = "hep-th",
    doi = "10.1007/JHEP09(2022)177",
    journal = "JHEP",
    volume = "09",
    pages = "177",
    year = "2022"
}

@article{Hasenbusch:2010hkh,
    author = "Hasenbusch, Martin",
    title = "{Finite size scaling study of lattice models in the three-dimensional Ising universality class}",
    eprint = "1004.4486",
    archivePrefix = "arXiv",
    primaryClass = "cond-mat.stat-mech",
    doi = "10.1103/PhysRevB.82.174433",
    journal = "Phys. Rev. B",
    volume = "82",
    pages = "174433",
    year = "2010"
}

@article{Lima:2025sqa,
    author = "Lima, David and Lopes, J. M. Viana Parente and Matos, Jose and Penedones, Joao",
    title = "{Effective string theory on a torus: the 3d Ising domain wall}",
    eprint = "2510.15206",
    archivePrefix = "arXiv",
    primaryClass = "hep-th",
    doi = "10.1007/JHEP07(2026)267",
    journal = "JHEP",
    volume = "07",
    pages = "267",
    year = "2026"
}

@article{Lopes:2026erz,
    author = "Lopes, J. M. Viana Parente and Matos, Jos{\'e} and Penedones, Joao",
    title = "{Effective strings and particles interacting in 3D: the Ising model}",
    eprint = "2604.08670",
    archivePrefix = "arXiv",
    primaryClass = "hep-th",
    doi = "10.1007/JHEP09(2026)201",
    journal = "JHEP",
    volume = "09",
    pages = "201",
    year = "2026"
}

@article{Fucci:2017weg,
    author = "Fucci, Guglielmo and Kirsten, Klaus",
    title = "{Some new results for the one-loop mass correction to the compactified $\lambda\phi^{4}$ theory}",
    eprint = "1704.03901",
    archivePrefix = "arXiv",
    primaryClass = "hep-th",
    doi = "10.1063/1.5006657",
    journal = "J. Math. Phys.",
    volume = "59",
    number = "3",
    pages = "033503",
    year = "2018"
}

@article{Sachrajda:2004mi,
    author = "Sachrajda, C. T. and Villadoro, G.",
    title = "{Twisted boundary conditions in lattice simulations}",
    eprint = "hep-lat/0411033",
    archivePrefix = "arXiv",
    reportNumber = "ROMA-1393-04, SHEP-0436",
    doi = "10.1016/j.physletb.2005.01.033",
    journal = "Phys. Lett. B",
    volume = "609",
    pages = "73--85",
    year = "2005"
}

@article{Colangelo:2016wgs,
    author = "Colangelo, Gilberto and Vaghi, Alessio",
    title = "{Pseudoscalar mesons in a finite cubic volume with twisted boundary conditions}",
    eprint = "1607.00916",
    archivePrefix = "arXiv",
    primaryClass = "hep-lat",
    doi = "10.1007/JHEP07(2016)134",
    journal = "JHEP",
    volume = "07",
    pages = "134",
    year = "2016"
}

@article{Colangelo:2006mp,
    author = "Colangelo, Gilberto and Haefeli, Christoph",
    title = "{Finite volume effects for the pion mass at two loops}",
    eprint = "hep-lat/0602017",
    archivePrefix = "arXiv",
    doi = "10.1016/j.nuclphysb.2006.03.010",
    journal = "Nucl. Phys. B",
    volume = "744",
    pages = "14--33",
    year = "2006"
}

@article{Bugrij:2004sac,
    author = "Bugrij, A. I. and Lisovyy, O.",
    title = "{Correlation function of the two-dimensional Ising model on a finite lattice. II}",
    eprint = "0708.3643",
    archivePrefix = "arXiv",
    primaryClass = "nlin.SI",
    doi = "10.1023/B:TAMP.0000033035.90327.1f",
    journal = "Theor. Math. Phys.",
    volume = "140",
    pages = "987-1000; Teor. Mat. Fiz. 140 (2004) 113-127",
    year = "2004"
}

@article{Abraham:1988yw,
    author = "Abraham, D. B. and Ko, L. F. and Svrakic, N. M.",
    title = "{ISING MODEL WITH ADJUSTABLE BOUNDARY CONDITIONS: EXACT RESULTS FOR FINITE LATTICE MASS GAPS}",
    reportNumber = "Print-88-0884",
    doi = "10.1103/PhysRevLett.61.2393",
    journal = "Phys. Rev. Lett.",
    volume = "61",
    pages = "2393",
    year = "1988"
}

@article{Sachdev:1995bf,
    author = "Sachdev, Subir",
    title = "{Universal, finite temperature, crossover functions of the quantum transition in the Ising chain in a transverse field}",
    eprint = "cond-mat/9509147",
    archivePrefix = "arXiv",
    doi = "10.1016/0550-3213(95)00657-5",
    journal = "Nucl. Phys. B",
    volume = "464",
    pages = "576--595",
    year = "1996"
}

@dataset{ChenFitzpatrickKarateev2022Data,
  author       = {Chen, Hongbin and
                  Fitzpatrick, Liam and
                  Karateev, Denis},
  title        = {Numerical data for scattering amplitudes of
                   massive scalar particles in d>2    },
  month        = jul,
  year         = 2022,
  publisher    = {Zenodo},
  doi          = {10.5281/zenodo.6891946},
  url          = {https://doi.org/10.5281/zenodo.6891946},
}

@article{Chamati2008FiniteSize,
doi = {10.1088/1751-8113/41/37/375002},
url = {https://doi.org/10.1088/1751-8113/41/37/375002},
year = {2008},
month = {aug},
publisher = {},
volume = {41},
number = {37},
pages = {375002},
author = {Chamati, H},
title = {Finite-size effects in the spherical model of finite thickness},
journal = {Journal of Physics A: Mathematical and Theoretical},
}

@article{BarratScreeningMassInPrep,
    author = "Barrat, Julien",
    title = "{Screening mass of the critical $3d$ Ising model from thermal bootstrap}",
    eprint = "2612.00158",
    archivePrefix = "arXiv",
    primaryClass = "hep-th",
    month = "11",
    year = "2026"
}

@article{SubirSecondMommentum,
    author = "Wei, Julia and Sandvik, Anders W. and Yao, Norman Y. and Sachdev, Subir",
    title = "{Thermal quantum criticality of the Ising model in two spatial dimensions}",
    eprint = "2612.00151",
    archivePrefix = "arXiv",
    primaryClass = "cond-mat.str-el",
    month = "11",
    year = "2026"
}

@article{Lebowitz1974GHS,
  author  = {Lebowitz, Joel L.},
  title   = {{GHS} and other inequalities},
  journal = {Communications in Mathematical Physics},
  year    = {1974},
  volume  = {35},
  pages   = {87--92},
  doi     = {10.1007/BF01646608}
}

@article{OttVelenik2019,
  author  = {Ott, S{\'e}bastien and Velenik, Yvan},
  title   = {Asymptotics of even--even correlations in the {Ising} model},
  journal = {Probability Theory and Related Fields},
  year    = {2019},
  volume  = {175},
  pages   = {309--340},
  doi     = {10.1007/s00440-018-0890-5}
}

@article{Wolff:1990,
    author  = {Wolff, Ulli},
    title   = {Asymptotic freedom and mass generation
               in the {O(3)} nonlinear sigma model},
    journal = {Nucl. Phys. B},
    volume  = {334},
    pages   = {581--610},
    year    = {1990},
    doi     = {10.1016/0550-3213(90)90313-3}
}

@article{Ruge:1994,
    author  = {Ruge, C. and Zhu, P. and Wagner, F.},
    title   = {Correlation function in Ising models},
    journal = {Physica A},
    volume  = {209},
    pages   = {431--443},
    year    = {1994},
    eprint  = {hep-lat/9403009},
    archivePrefix = {arXiv},
    doi     = {10.1016/0378-4371(94)90195-3}
}

@article{ColangeloDurrHaefeli2005,
    author = {Colangelo, Gilberto and D{\"u}rr, Stephan and Haefeli, Christoph},
    title = {Finite volume effects for meson masses and decay constants},
    journal = {Nucl. Phys. B},
    volume = {721},
    pages = {136--174},
    year = {2005},
    doi = {10.1016/j.nuclphysb.2005.05.015},
    eprint = {hep-lat/0503014},
    archivePrefix = {arXiv}
}

@article{ColangeloFuhrerLanz2010,
    author = {Colangelo, Gilberto and Fuhrer, Andreas and Lanz, Stefan},
    title = {Finite volume effects for nucleon and heavy meson masses},
    journal = {Phys. Rev. D},
    volume = {82},
    pages = {034506},
    year = {2010},
    doi = {10.1103/PhysRevD.82.034506},
    eprint = {1005.1485},
    archivePrefix = {arXiv},
    primaryClass = {hep-lat}
}

@article{Briceno2014Twisted,
    author = {Brice{\~n}o, Ra{\'u}l A. and Davoudi, Zohreh and Luu, Thomas C. and Savage, Martin J.},
    title = {Two-baryon systems with twisted boundary conditions},
    journal = {Phys. Rev. D},
    volume = {89},
    pages = {074509},
    year = {2014},
    doi = {10.1103/PhysRevD.89.074509},
    eprint = {1311.7686},
    archivePrefix = {arXiv},
    primaryClass = {hep-lat}
}

@article{Bajnok2018Moving,
    author = {Bajnok, Zolt{\'a}n and Balog, J{\'a}nos and L{\'a}jer, M{\'a}rton and Wu, Chao},
    title = {Field theoretical derivation of L{\"u}scher's formula and calculation of finite volume form factors},
    journal = {JHEP},
    volume = {07},
    pages = {174},
    year = {2018},
    doi = {10.1007/JHEP07(2018)174},
    eprint = {1802.04021},
    archivePrefix = {arXiv},
    primaryClass = {hep-th}
}

@article{KellySherman1968,
    author = {Kelly, D. G. and Sherman, S.},
    title = {General Griffiths' Inequalities on Correlations in Ising Ferromagnets},
    journal = {J. Math. Phys.},
    volume = {9},
    pages = {466--484},
    year = {1968},
    doi = {10.1063/1.1664600}
}

\appendix

\section{Comparison with the two-dimensional Ising theory }

\label{sec:ising2d}

The two-dimensional Ising model provides an exact comparison for the
finite-circle corrections and their scattering interpretation. Its
massive scaling limit consists of free Majorana fermions, yet the
spin screening gaps receive nonzero corrections because the spin operator
connects different fermionic boundary sectors. These corrections can
be reproduced at leading winding order through Lüscher's relation,
where the Majorana S-matrix $S=-1$ reflects exchange statistics rather
than dynamical interactions.

For the disordered square-lattice Ising model, the infinite-volume
mass is $m=-\log\tanh\beta-2\beta$, and the one-fermion dispersion
is 
\begin{equation}
\gamma(p)=2\operatorname{arsinh}\sqrt{\sinh^{2}(m/2)+\sin^{2}(p/2)}
\end{equation}
\cite{Bugrij:2004sac}. The fermionic Hilbert space contains Ramond
(R) and Neveu-Schwarz (NS) sectors, with periodic and antiperiodic
fermionic momenta, respectively. Their vacuum-energy difference is
\begin{equation}
f_{L_{z}}\equiv E_{0,\mathrm{R}}-E_{0,\mathrm{NS}}=\frac{1}{2}\sum^{L_{z}-1}_{j=0}\left[\gamma\left(\frac{2\pi(j+1/2)}{L_{z}}\right)-\gamma\left(\frac{2\pi j}{L_{z}}\right)\right].
\end{equation}

Since the spin operator exchanges the fermionic sectors, the screening
gaps contain both a fermionic excitation energy and the corresponding
vacuum-energy difference. The exact transfer-matrix spectrum gives
\cite{Bugrij:2004sac,Abraham:1988yw} 
\begin{equation}
\kappa_{P,2d}=L_{z}m+L_{z}f_{L_{z}},\qquad\kappa_{AP,2d}=L_{z}\gamma(\pi/L_{z})-L_{z}f_{L_{z}}.
\end{equation}
Taking $m\to0$ and $L_{z}\to\infty$ at fixed $x=mL_{z}$, Poisson
resummation of the vacuum-energy difference yields 
\begin{equation}
F(x)\equiv\lim L_{z}f_{L_{z}}=\frac{2x}{\pi}\sum_{\substack{n\geq1\\
n\ \mathrm{odd}
}
}\frac{K_{1}(nx)}{n},
\end{equation}
where only odd windings survive. The dimensionless screening gaps
become 
\begin{equation}
\kappa_{P,2d}(x)=x+F(x),\qquad\kappa_{AP,2d}(x)=\sqrt{x^{2}+\pi^{2}}-F(x).\label{eq:ising2d-scaling-gaps}
\end{equation}
The periodic result in eq. \eqref{eq:ising2d-scaling-gaps} agrees
with the exact inverse-correlation-length scaling function obtained
in \cite{Sachdev:1995bf} on the disordered side. At criticality,
$F(0)=\pi/4$, giving $\kappa_{P,2d}(0)=\pi/4$ and $\kappa_{AP,2d}(0)=3\pi/4$.
At large circumference, the leading winding gives $F(x)=2xK_{1}(x)/\pi+O(\sqrt{x}e^{-3x})$.

The same leading correction follows from the $1+1$-dimensional Lüscher
relation \cite{Klassen:1990ub}. For the Majorana S-matrix $S(\vartheta)=-1$,
the leading winding contribution to the spin screening gap is 
\begin{equation}
\left.\frac{\delta m_{\mathrm{spin}}}{m}\right|_{F}=-\int^{\infty}_{-\infty}\frac{d\vartheta}{2\pi}\cosh\vartheta\left[S\left(\vartheta+\frac{i\pi}{2}\right)-1\right]e^{-x\cosh\vartheta}=\frac{2}{\pi}K_{1}(x).
\end{equation}
This agrees with the leading term of the exact periodic shift, $(\kappa_{P,2d}-x)/x=F(x)/x$.
In the anti-periodic sector, the interchange of the fermionic vacuum
sectors reverses the sign of this contribution.

Using the same squared-gap subtractions as in the three-dimensional
analysis, 
\begin{equation}
\delta\kappa^{2}_{P,2d}=\kappa^{2}_{P,2d}-x^{2},\qquad\delta\kappa^{2}_{AP,2d}=\kappa^{2}_{AP,2d}-x^{2}-\pi^{2},
\end{equation}
the exact expressions give 
\begin{equation}
\delta\kappa^{2}_{AP,2d}-\delta\kappa^{2}_{P,2d}=-2F(x)\left(x+\sqrt{x^{2}+\pi^{2}}\right).
\end{equation}
The corresponding ratio to the periodic squared-gap shift is 
\begin{equation}
\frac{\delta\kappa^{2}_{AP,2d}-\delta\kappa^{2}_{P,2d}}{\delta\kappa^{2}_{P,2d}}=-\frac{2\left[x+\sqrt{x^{2}+\pi^{2}}\right]}{2x+F(x)}.
\end{equation}

Consequently, 
\begin{equation}
\frac{\delta\kappa^{2}_{AP,2d}-\delta\kappa^{2}_{P,2d}}{x(\kappa_{P,2d}-x)}=-2\left(1+\sqrt{1+\frac{\pi^{2}}{x^{2}}}\right)\underset{x\to\infty}{\longrightarrow}-4.
\end{equation}

The limiting ratio{} tests the relative winding{}
contributions rather than the{} interaction strength,
since it also holds for free Majorana particles. In the disordered
three-dimensional Ising theory, the lightest{} particle
is a bosonic{} scalar whose subtracted{}
mass shift vanishes in the free limit. The leading{}
single-particle winding correction then probes the connected decompactified{}
forward scattering{} amplitude.

\section{Derivative-interaction check }\label{sec:derivative-check}

We illustrate the inverse-$x$ corrections to the
finite-circle screening gaps{} using the four-derivative
interaction 
\begin{equation}
\mathcal{L}_{E,\partial}=\frac{\lambda_{\partial}}{8}\left[(\partial_{\mu}\phi)(\partial_{\mu}\phi)\right]^{2},\qquad[\lambda_{\partial}]=\mathrm{mass}^{-3}.
\end{equation}
For identical on-shell scalars, a two-derivative contact amplitude
is proportional to $s+t+u=4m^{2}$ and therefore has no nontrivial
momentum dependence.

At first order in $\lambda_{\partial}$, the tadpole diagram with
external Euclidean momentum $p$ has the integrand 
\begin{equation}
\frac{\lambda_{\partial}}{2}\frac{p^{2}q^{2}+2(p\cdot q)^{2}}{q^{2}+m^{2}}.
\end{equation}
We evaluate the finite-circle correction at the periodic on-shell
pole, $p=(im,0,0)$, where $p^{2}=-m^{2}$ and $(p\cdot q)^{2}=-m^{2}q^{2}_{0}$.
Using $q^{2}/(q^{2}+m^{2})=1-m^{2}/(q^{2}+m^{2})$, the momentum-independent
contact term vanishes for nonzero winding images. The remaining contribution
can be expressed through the infinite-volume propagator $G_{\infty}(r)=e^{-mr}/(4\pi r)$.{}
Introduce an auxiliary separation $\tau$ conjugate to $q_{0}$, keeping
the winding separation $r$ fixed, and define $G_{r}(\tau)=G_{\infty}(\sqrt{r^{2}+\tau^{2}})$.{}
For a winding separation $r>0$, the required momentum integral is
\[
\int\frac{d^{3}q}{(2\pi)^{3}}\frac{q^{2}_{0}e^{iq_{z}r}}{q^{2}+m^{2}}=-G^{\prime\prime}_{r}(0)=\frac{e^{-mr}}{4\pi}\left(\frac{m}{r^{2}}+\frac{1}{r^{3}}\right).
\]
 Summing the nonzero winding images gives the correction relative
to the decompactified theory,
\begin{equation}
\delta\kappa^{2}_{P,\partial}=\frac{\lambda_{\partial}L^{2}_{z}}{2}\sum_{n\neq0}\left[m^{4}-2m^{2}\left(\frac{m}{r_{n}}+\frac{1}{r^{2}_{n}}\right)\right]G_{\infty}(r_{n}),\qquad r_{n}=|n|L_{z}.
\end{equation}
Adding the quartic tadpole and retaining $n=\pm1${}
gives 
\begin{equation}
\left.\delta\kappa^{2}_{P}\right|_{|n|=1}=\frac{L_{z}e^{-x}}{4\pi}\left[\lambda_{4}+\lambda_{\partial}m^{4}\left(1-\frac{2}{x}-\frac{2}{x^{2}}\right)\right].
\end{equation}
Expanding $\kappa_{P}=\sqrt{x^{2}+\delta\kappa^{2}_{P}}$ to first
order in the couplings yields 
\begin{equation}
\left.(\kappa_{P}-x)\right|_{|n|=1}=\frac{e^{-x}}{8\pi m}\left[\lambda_{4}+\lambda_{\partial}m^{4}\left(1-\frac{2}{x}-\frac{2}{x^{2}}\right)\right].\label{eq:derivative-tail}
\end{equation}

The corresponding tree-level forward amplitude is 
\begin{equation}
\mathcal{A}_{\mathrm{tree}}(\nu)=-\lambda_{4}-\lambda_{\partial}(m^{4}+2m^{2}\nu^{2}).
\end{equation}
Using the relations in sec.~\ref{ssec:wrapping-predictions}
gives $c_{1}=-\lambda_{\partial}m^{3}/(4\pi)$, in agreement with
the{} first inverse-$x$ correction{}
above. 

\section{Absence of even bound states in the disordered phase}\label{app:bound_state}

The S-matrix bootstrap bounds in \cite{Chen:2022nym}
assume that the elastic amplitude of the lightest $\mathbb{Z}_{2}$-odd
particle $A$, of mass $m$, has no bound-state poles. In the massive
disordered Ising theory, this follows from ferromagnetic correlation
inequalities. 

Consider the infinite-volume nearest-neighbour Ising model with $\beta<\beta_{c}$.
Let $s_{1},s_{2}$ lie in a bounded region and $s_{3},s_{4}$ in another
bounded region separated by a distance $r$. The GKS and Lebowitz inequalities give \cite{KellySherman1968,Lebowitz1974GHS}
\[
0\leq\langle s_{1}s_{2}s_{3}s_{4}\rangle-\langle s_{1}s_{2}\rangle\langle s_{3}s_{4}\rangle\leq\langle s_{1}s_{3}\rangle\langle s_{2}s_{4}\rangle+\langle s_{1}s_{4}\rangle\langle s_{2}s_{3}\rangle
\]
The spin correlations connecting the two regions decay as $e^{-mr+o(r)}$,
where $m$ is the inverse spin correlation length. Consequently, the
connected correlator of the two even bilinears decays at least as
fast as $e^{-2mr+o(r)}$. An even particle of mass $M<2m$ coupling
to these bilinears would instead produce a slower-decaying contribution
proportional to $e^{-Mr}$, contradicting the inequality asymptotically. 

Connected correlations of even spin monomials have exponential decay
rate $2m$ throughout the disordered phase \cite{OttVelenik2019}.
Correlations of general local $\mathbb{Z}_{2}$-even observables therefore
decay at least as fast, excluding even-sector states below $2m$ by
reflection positivity. Since a bound-state pole in $\ensuremath{AA\to AA}$
would require such a state, the corresponding assumption of the S-matrix
bootstrap \cite{Chen:2022nym} is satisfied.

\end{document}